\documentclass[11pt]{article}
\usepackage{titlesec}
\usepackage{graphicx}
\usepackage{xcolor}
\usepackage{amsmath}
\usepackage[utf8]{inputenc}
\DeclareUnicodeCharacter{2212}{-}
\usepackage{float}
\usepackage{amsfonts}
\usepackage[sorting=none, style=nature]{biblatex}  
\usepackage{caption}
\usepackage[left=2.54cm,right=2.54cm]{geometry}
\usepackage{csvsimple}
\usepackage{tikz}
\usepackage{abstract}
\usepackage{authblk}
\usepackage{microtype}
\title{Spectral Bias in Diffusion Models for 2-D Turbulence:\\
A Signal-to-Noise Analysis of High-Wavenumber Reconstruction}
\author{Leonard Lupin-Jimenez}
\author{Tao Sato-Perry}
\author{Anish Sambamurthy}
\author{Ashesh Chattopadhyay}
\affil{University of California, Santa Cruz, Santa Cruz, CA, USA}

\date{}

\makeatletter
\newcommand{\correspondingauthor}[1]{%
  \begingroup
  \renewcommand{\thefootnote}{}%
  \renewcommand{\@makefntext}[1]{\noindent##1}%
  \footnotetext{Corresponding author: #1}%
  \endgroup}
\makeatother

\begin{document}
\maketitle
\correspondingauthor{Ashesh Chattopadhyay, \texttt{aschatto@ucsc.edu}}
\begin{abstract}
\noindent
Generative models are increasingly used as surrogate emulators for turbulent flows, but they struggle to reconstruct small-scale, high-wavenumber features, violating the physical spectral properties in these systems. For diffusion generative models, we theoretically explain this spectral bias for 2-D Navier--Stokes turbulence. Decomposing the noised power spectrum of a Denoising Diffusion Probabilistic Model (DDPM) into signal and noise contributions gives a wavenumber- and time-resolved signal-to-noise ratio (SNR). From this we define the $k$-crossover wavenumber $k_c(\tau)$, the scale at which signal and noise contribute equal power at diffusion step $\tau$. The trained models reconstruct wavenumbers in the order $k_c(\tau)$ traverses them, and at a fixed wavenumber in the enstrophy-cascade range, a scheduler that reconstructs $k_c(\tau)$ more quickly results in a higher reconstruction error. We test these predictions on a sweep of $28$ DDPMs spanning seven forcings and four power-law scheduler exponents. The empirical $k_c(\tau)$ tracks the analytical prediction to within a few wavenumbers. The reverse diffusion process recovers spectral bands in the predicted time-reversed order, and the final-step normalized spectral error increases as you move to higher spectral modes above the forcing wavenumber. At fixed wavenumber in the inertial range, a band that receives more reverse steps under a gentler scheduler tends to have a lower error relative to a linear reference reconstruction, although within a single schedule the dependence of the error on the step count is weak. Scale-local kurtosis shows that spectral accuracy does not necessarily extend to fourth-order statistics. We also introduce a method to invert the crossover condition that gives a scheduler construction whose per-band budget matches a target spectrum.
\end{abstract}
\section{Introduction}

Score-Based Generative Models (SGMs)~\cite{song2020score} and Denoising Diffusion Probabilistic Models (DDPMs)~\cite{ho2020denoising} are increasingly used as surrogate emulators or super-resolution operators in engineering and geophysical fluid dynamics~\cite{li2024generative,asefi2025generative,shu2023physics,oommen2025integrating}, part of a suite of generative models used for high-dimensional physical systems in scientific machine learning (SciML). Many of these models were initially designed for perceptual tasks such as image and text synthesis. However, in their adoption to physical processes such as turbulence modeling, they must demonstrate quantitative physical consistency, not just qualitative sharp images, i.e., the generated samples should obey the governing equations and reproduce the statistics of both large- and small-scale features.

We focus on one hallmark of physical consistency for turbulent systems, Fourier spectral accuracy. In 2-D Navier--Stokes turbulence the energy spectrum follows a dual cascade. An inverse energy cascade transfers energy from small to large scales, and a forward enstrophy cascade transfers enstrophy from large to small scales. With a constant forcing imposed at a wavenumber $k_f$, the system reaches a statistically stationary spectral profile. This makes 2-D turbulence a controlled testbed for the spectral features of more complex systems such as geophysical atmospheric flows. Applied to such systems, diffusion models reproduce large-scale features well but systematically fail at small-scale features corresponding to high wavenumbers, as do other data-driven neural networks~\cite{chattopadhyay2023challenges,mojgani2024interpretable,ng2024spectrum}. The high-wavenumber spectrum encodes the enstrophy-dissipation mechanism, and in a chaotic system, errors do not stay localized in scale.

Through nonlinear advection, small-scale errors scatter to all scales and drive an emulated state out of distribution over time~\cite{chattopadhyay2023challenges}. A diffusion model that fails to recover the high-wavenumber spectrum therefore cannot be trusted for long-term integration or for closure modeling in Large Eddy Simulations.

This paper asks why diffusive generative model high-wavenumber reconstruction is poor, whether the difficulty can be predicted from spectral properties of the data, and can the generative process be tailored to mitigate this error. The forward diffusion process does not destroy information uniformly across different length scales. Since the 1-D reduced vorticity spectrum on which the models are trained falls quickly as $k^{-2}$ to $k^{-3}$ above the forcing scale, high-wavenumber modes carry little power and fall below unit signal-to-noise ratio (SNR) within a few forward steps. By the time-reversal symmetry of diffusion, the reverse process is then allotted relatively fewer steps to reconstruct those modes. This separate effect compounds on the known spectral bias of neural networks, which fit low-frequency functions first~\cite{rahaman2019spectral}, and it arises from the diffusion framework itself.

We describe this effect through the $k$-crossover wavenumber $k_c(\tau)$, the scale at which the signal and noise components of the noised spectrum contribute equal power at step $\tau$. $k_c(\tau)$ is set jointly by the data spectrum and the noise scheduler; it fixes the order in which the reverse process reconstructs spectral bands, and that the scheduler power sets the per-band reverse-step budget. We then validate these predictions on a sweep of $28$ DDPMs, varying the two parameters the theory identifies as highly controlling: the forcing wavenumber of the data and the power exponent of the scheduler. 

The contributions and results this paper finds are:

\begin{itemize}
\item   A definition of the $k$-crossover wavenumber $k_c(\tau)$ as a single quantity governing wavenumber-dependent reconstruction from the closed-form signal-to-noise decomposition of the DDPM forward spectrum.
\item The per-step evidence lower bound (ELBO) loss, written in the Fourier domain, drives the model to learn spectral bands in the order $k_c(\tau)$ traverses them, low to high $k$, and that an aggressive scheduler reduces the reverse-step budget for the wavenumbers near the forcing scale.
\item  Experiments across a sweep of forcing wavenumbers and scheduler powers indicate that the calibrated crossover matches the empirical forward and reverse trajectories, and the reverse process reconstructs bands in the time-reversed order.
\item A larger step budget lowers the error relative to a linear Wiener reference in most cases, that the dependence within a single schedule is weak, and that spectral accuracy does not extend to scale-local fourth-order statistics.
\item A method to invert the unit-SNR condition into a construction for a scheduler whose per-band budget matches a target spectrum.
\end{itemize}

The ingredients used to design these analyses have antecedents. Diffusion frameworks generate images large to small scale in frequency space, and this has been observed and formalized. Dieleman describes diffusion as approximate spectral autoregression~\cite{dieleman2024spectral}, and generative models built on explicitly scale-ordered corruption processes include inverse heat dissipation~\cite{rissanen2023generative}, blurring diffusion~\cite{hoogeboom2023blurring}, and wavelet score-based models~\cite{guth2022wavelet}. Falck et al.~\cite{falck2025fourier} show that under the white-noise forward process high-frequency components lose SNR earlier and faster than low-frequency ones, and that a forward process with equal SNR across frequencies improves high-frequency generation. Colored noise has also been used to steer what a model learns at each scale~\cite{jiralerspong2025shaping}. The noise schedule and the per-noise-level loss weighting shape what a generative model learns, and motivate reweighting strategies and schedule redesign~\cite{choi2022perception,hang2023minsnr,karras2022elucidating}. The optimal schedule shifts with image resolution because resolution changes the per-pixel SNR~\cite{chen2023importance,hoogeboom2023simple}. Spectral analysis of diffusion on Gaussian-distributed data has been used to design schedules~\cite{benita2025spectral}, and per-instance schedules have been derived from the power spectrum of each image~\cite{esteves2026spectrally}. In SciML, the high-wavenumber spectral deficit of diffusion models for turbulence has been documented empirically~\cite{sambamurthy2025lazy}, and iterative refinement with a decreasing noise schedule improves the representation of low-amplitude spectral components in autoregressive neural PDE solvers~\cite{lippe2023pderefiner}.

\section{Theory}
\label{sec:theory}

\subsection{DDPM forward and reverse processes}

A DDPM corrupts a clean sample $x_0$ through a fixed forward Markov chain that adds Gaussian noise at each step, then learns to reverse it~\cite{ho2020denoising}. The single-step forward transition is variance-preserving,
\begin{equation}
\label{eq:forward_step}
x_{\tau+1} = \sqrt{1-\beta_{\tau+1}}\, x_{\tau} + \sqrt{\beta_{\tau+1}}\, \eta_{\tau+1}, \quad \eta_{\tau+1} \sim \mathcal{N}(0, I),
\end{equation}
where $\beta_\tau \in (0,1)$ is the noise scheduler and $\tau \in \{0, \dots, \tau_f\}$ indexes diffusion time. The variance-preserving form ensures that as $\tau \to \tau_f$, the marginal $p(x_{\tau_f})$ approaches an isotropic standard Gaussian, regardless of starting sample $x_0$. With $\alpha_\tau = 1 - \beta_\tau$ and $\bar{\alpha}_\tau = \prod_{i=1}^{\tau} \alpha_i$, this chain of diffusion steps results in a closed-form marginal for $x_\tau$,
\begin{equation}
\label{eq:closed_form_noising}
x_\tau = \sqrt{\bar{\alpha}_\tau}\, x_0 + \sqrt{1-\bar{\alpha}_\tau}\, \varepsilon, \quad \varepsilon \sim \mathcal{N}(0, I).
\end{equation}
This describes the mixture of signal information that appears in $x_\tau$: $\bar{\alpha}_\tau$ controls the mixing ratio between signal ($\sqrt{\bar{\alpha}_\tau}\, x_0$) and noise ($\sqrt{1-\bar{\alpha}_\tau}\, \varepsilon$). At the extremes, $\bar{\alpha}_0 = 1$ the sample is pure signal, and at $\bar{\alpha}_{\tau_f} \approx 0$ it is pure noise. The reverse process is the learned chain $p_\theta(x_{\tau-1} \mid x_\tau) \approx \mathcal{N}(x_{\tau-1}; \mu_\theta(x_\tau, \tau), \sigma_\tau^2 I)$, well approximated by Gaussian transitions when each step adds only a small amount of noise that can be characterized by its mean $\mu_\theta$ and $\sigma_\tau^2 $. 

\begin{figure}[H]
    \centering
    \includegraphics[width=0.6\textwidth]{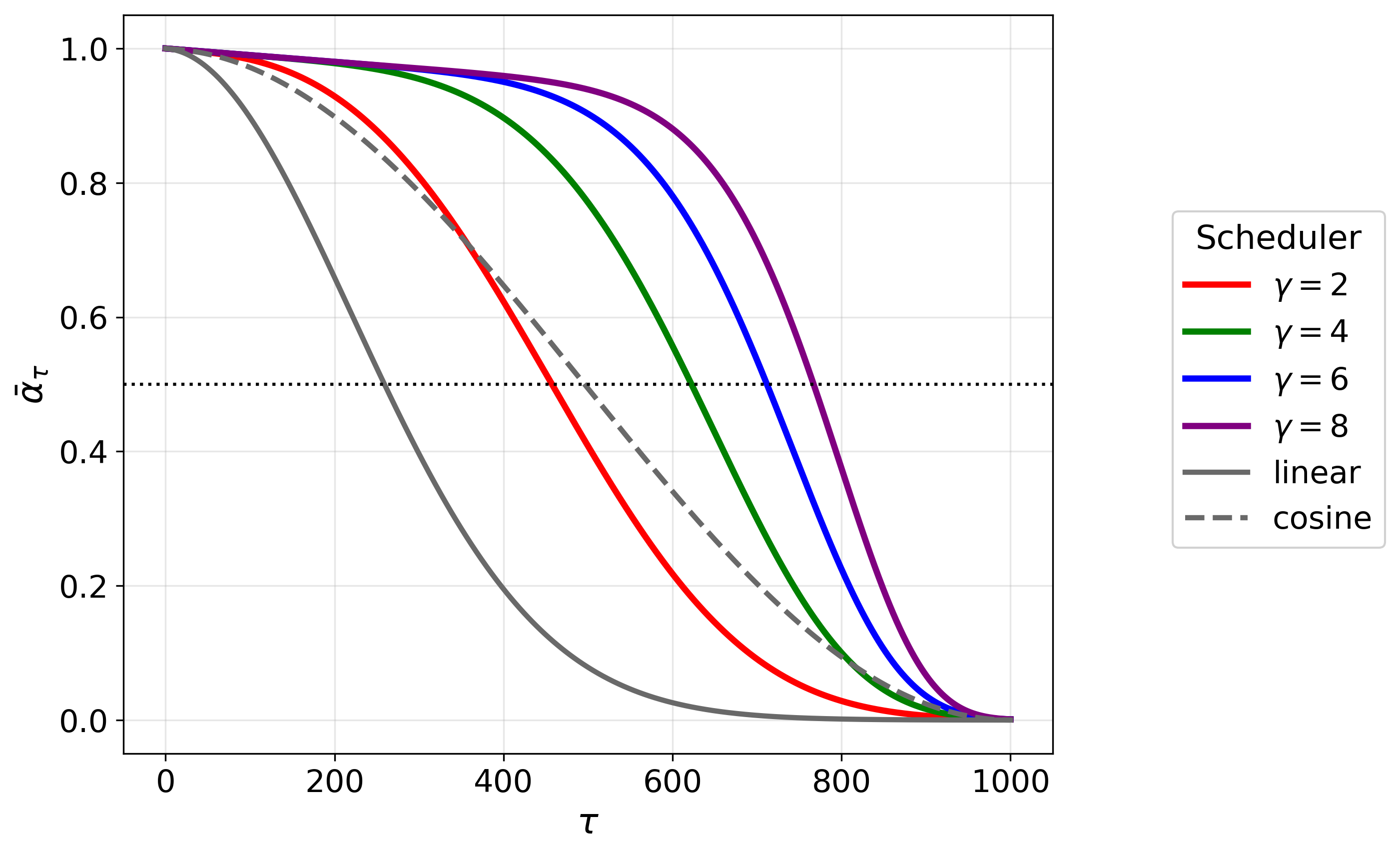}
    \caption{Cumulative scheduler $\bar{\alpha}_\tau$ for power exponents $\gamma \in \{2, 4, 6, 8\}$ (Eq.~\eqref{eq:power_scheduler}), with $\beta_f$ set per $\gamma$ so that $\bar{\alpha}_{\tau_f} \approx 10^{-3}$ for every $\gamma$ (Section~\ref{sec:sweep}), and with the standard linear~\cite{ho2020denoising} (gray solid) and cosine~\cite{nichol2021improved} (gray dashed) schedules for reference; the dotted line marks $\bar{\alpha}_\tau = 0.5$. A lower $\gamma$ is more aggressive, sending data to noise earlier in the forward process. The linear schedule decays earlier than every power schedule shown, and the cosine schedule falls between $\gamma = 2$ and $\gamma = 4$.}
    \label{fig:power_compare}
\end{figure}

DDPM is trained by a noise-prediction mean-squared error (MSE),
\begin{equation}
\label{eq:ddpm_loss}
\mathcal{L}(\theta) = \mathbb{E}_{x_0, \tau, \varepsilon}\left[ \left\| \mathrm{NN}_\theta(x_\tau, \tau) - \varepsilon \right\|_2^2 \right],
\end{equation}
where $\mathrm{NN}_\theta$ is the denoising network, chosen to be a U-Net in this paper's experiments. We use a power-law scheduler in our training ablations:
\begin{equation}
\label{eq:power_scheduler}
\beta_\tau = \beta_s + (\beta_f - \beta_s)\left(\tfrac{\tau}{\tau_f}\right)^\gamma.
\end{equation}
A power scheduler is chosen over the linear~\cite{ho2020denoising} and cosine~\cite{nichol2021improved} schedules because the single exponent $\gamma$ parameterizes the noising rate. Since $\tau/\tau_f \leq 1$, a smaller $\gamma$ sends data to noise faster. We call such schedulers more aggressive (Fig.~\ref{fig:power_compare}).

\subsection{Spectral decomposition and the $k$-crossover}

Because Eq.~\eqref{eq:closed_form_noising} is linear, the Fourier transform of the noised field is $\tilde{x}_\tau(k) = \sqrt{\bar{\alpha}_\tau}\,\tilde{x}_0(k) + \sqrt{1-\bar{\alpha}_\tau}\,\tilde{\varepsilon}(k)$, where $\tilde{\varepsilon}(k)$ is white noise in the spectral domain. Taking the expected power spectrum and using the independence of $\tilde{x}_0$ and $\tilde{\varepsilon}$,
\begin{align}
\label{eq:spectrum_decomposition}
S_\tau(k) \equiv \mathbb{E}\!\left[|\tilde{x}_\tau(k)|^2\right]
&= \bar{\alpha}_\tau\, \mathbb{E}\!\left[|\tilde{x}_0(k)|^2\right] + (1-\bar{\alpha}_\tau)\, \mathbb{E}\!\left[|\tilde{\varepsilon}(k)|^2\right] \nonumber \\
&= \bar{\alpha}_\tau\, S_0(k) + (1-\bar{\alpha}_\tau),
\end{align}
where $S_0(k) = \mathbb{E}[|\tilde{x}_0(k)|^2]$ is the data spectrum and the final step uses the unit-variance convention $\mathbb{E}[|\tilde{\varepsilon}(k)|^2] = 1$. The DDPM forward-processed noised spectrum splits into a signal term $\bar{\alpha}_\tau S_0(k)$, which inherits the wavenumber dependence of the ground-truth data, and a white-noise term $(1-\bar{\alpha}_\tau)$, flat in $k$ for Gaussian noise. The $\tau$-dependent prefactors are independent of $k$; the wavenumber profiles are fixed by the data and noise statistics. The signal contribution prefactor $\bar{\alpha}_\tau$ decays uniformly across all $k$, but the relative signal-to-noise differs across scales because $S_0(k)$ spans orders of magnitude. Low-$k$ modes carry orders of magnitude more power than high-$k$ modes in turbulence, so even a small amount of forward noise dominates the highest wavenumbers while low wavenumbers stay intact for typical values of $\gamma$ chosen in these schedules.

We make this quantitative with the wavenumber- and time-resolved SNR, which resolves the scalar SNR $\bar{\alpha}_\tau/(1-\bar{\alpha}_\tau)$ of variational diffusion models~\cite{kingma2021variational} by wavenumber,
\begin{equation}
\label{eq:SNR_k_tau}
\mathrm{SNR}(k, \tau) = \frac{\bar{\alpha}_\tau\, S_0(k)}{1-\bar{\alpha}_\tau},
\end{equation}
which decreases monotonically in both $k$ (for any decaying spectrum) and $\tau$. Spectral modes with $\mathrm{SNR} \gg 1$ are signal-dominated, while modes with $\mathrm{SNR} \ll 1$ are noise-dominated. The boundary is the $k$-crossover wavenumber $k_c(\tau)$, defined by unit SNR,
\begin{equation}
\label{eq:SNR_unity}
\mathrm{SNR}(k_c, \tau) = \frac{\bar{\alpha}_\tau\, S_0(k_c)}{1-\bar{\alpha}_\tau} = 1.
\end{equation}
At a specific schedule step $\tau$, wavenumbers $k < k_c(\tau)$ are signal-dominated, while $k > k_c(\tau)$ are noise-dominated. As $\tau$ increases, $k_c(\tau)$ sweeps from the highest representable wavenumbers down to $k=0$, tracing the order in which spectral bands are destroyed. The shape of $k_c(\tau)$ is set jointly by the data spectrum $S_0(k)$ and the schedule $\bar{\alpha}_\tau$, which both control reconstruction accuracy, as we show in Section~\ref{sec:results}.

For 2-D Navier--Stokes turbulence forced at $k_f$, the stationary energy spectrum follows the Kraichnan dual cascade~\cite{kraichnan1967inertial,leith1968diffusion,batchelor1969computation,boffetta2012twodimensional}, an inverse energy cascade $\propto k^{-5/3}$ for $k < k_f$ and a forward enstrophy cascade $\propto k^{-3}$ for $k > k_f$. The corresponding enstrophy spectrum $Z(k) = k^2 E(k)$ scales as $k^{1/3}$ and $k^{-1}$. The models are trained on a vorticity field only, so the quantity entering Eq.~\eqref{eq:SNR_k_tau} is the corresponding 1-D spectrum of the vorticity field (Section~\ref{sec:diagnostics}). Equations~\eqref{eq:spectrum_decomposition}--\eqref{eq:SNR_unity} described above are written for a single Fourier mode $k$ with unit noise variance. In analyses here, $S_0(k)$ and $\mathrm{SNR}(k,\tau)$ are compared to the empirical 1-D reductions, where they are compared to averages of the per-mode quantities across runs. 

We model the data spectrum for dimensionally reduced 2-D turbulence as a continuous piecewise power law with free exponents,
\begin{equation}
\label{eq:power_inertial_2d}
S_0(k) =
\begin{cases}
A\, k^{-\lambda_1}, & k \leq k_f, \\[4pt]
A\, k_f^{\lambda_2-\lambda_1}\, k^{-\lambda_2}, & k > k_f,
\end{cases}
\end{equation}

with $A$ amplitude, $\lambda_1$ and $\lambda_2$ the low-$k$ and high-$k$ slopes, and the prefactor $k_f^{\lambda_2-\lambda_1}$ making the two branches continuous at $k = k_f$. The three parameters $(A, \lambda_1, \lambda_2)$ are fitted per forcing to the measured 1-D vorticity power spectrum, in units of the noise power $P_{\mathrm{noise}}$ of Section~\ref{sec:diagnostics}, by joint least squares in log-log coordinates on $1 \leq k < k_f - \delta$ and $k_f + \delta < k \leq 80$, with $\delta$ accounting for the forcing peak spread in spectral space. The fitted high-$k$ slope is $\lambda_2 = 1.95$--$2.87$, increasing with $k_f$ for $k_f \geq 4$, and the fitted low-$k$ slope is $\lambda_1 = 0.29$--$0.68$ for $k_f \geq 8$. The fitted high-$k$ slopes are steeper than the Kraichnan enstrophy-spectrum value of $1$, consistent with the steepening of the enstrophy-cascade spectrum by linear drag~\cite{boffetta2012twodimensional} and, at large $k_f$, with the short range between $k_f$ and the dissipative cutoff of Section~\ref{sec:bands}. For $k_f = 2$ and $4$ fewer than three wavenumbers lie below $k_f - \delta$, and $\lambda_1$ is not identified due to there being too few wavenumbers falling into this region. The 1-D low-$k$ branch therefore decays slightly, while the radial spectrum rises below $k_f$ (Fig.~\ref{fig:S_spectra} and Section~\ref{sec:diagnostics}).

\begin{figure}[H]
    \centering
    \includegraphics[width=\textwidth]{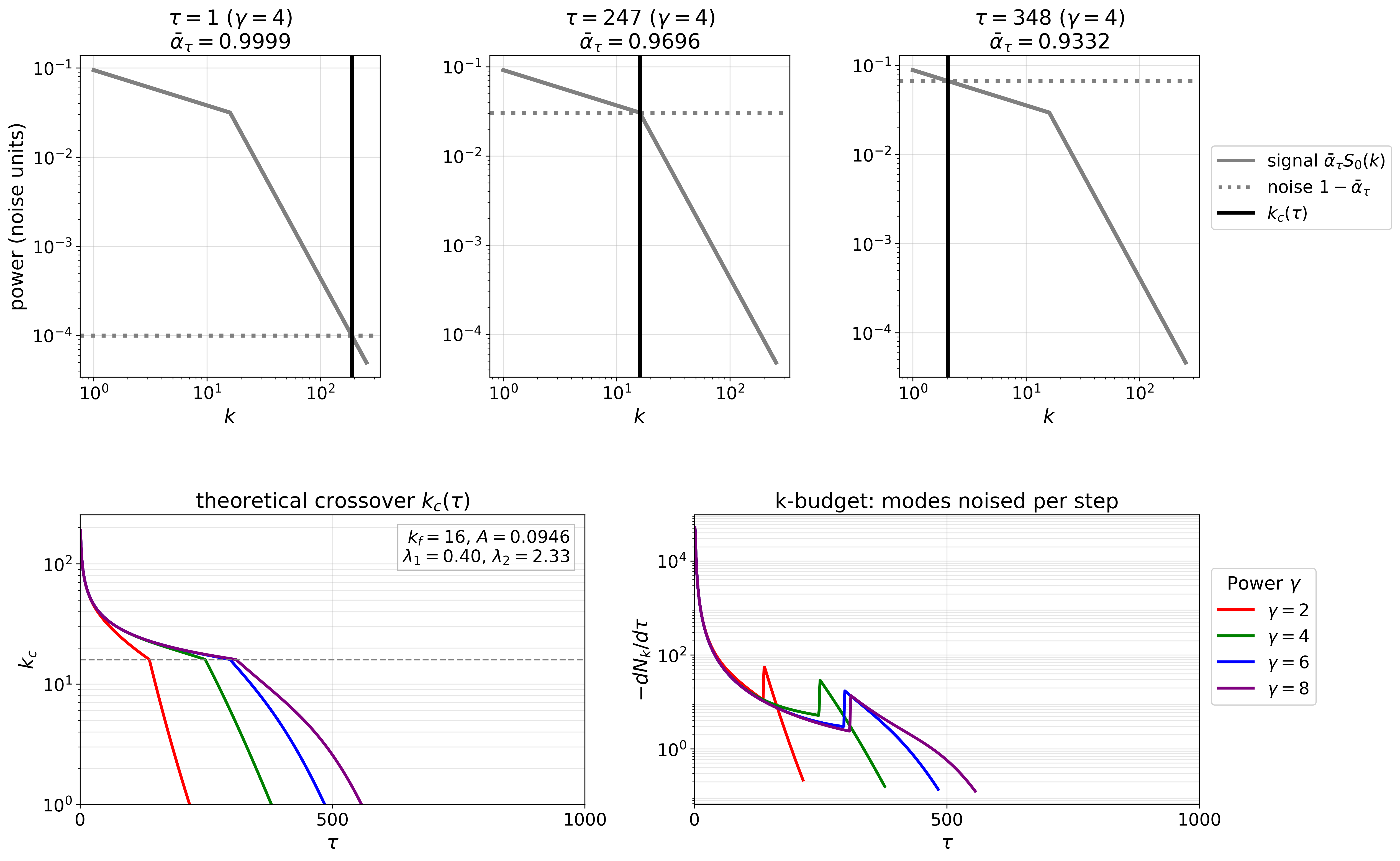}
    \caption{Signal-to-noise decomposition and the resulting crossover and mode budget for the model spectrum of Eq.~\eqref{eq:power_inertial_2d} fitted to the measured vorticity spectrum at $k_f = 16$ ($A = 0.0946$, $\lambda_1 = 0.40$, $\lambda_2 = 2.33$, in units of the noise power). Top row: signal component $\bar{\alpha}_\tau S_0(k)$ (gray solid) and white-noise floor $1 - \bar{\alpha}_\tau$ (gray dotted) at $\tau = 1$, $247$, and $348$ under the $\gamma = 4$ schedule, on log-log axes. The vertical black line marks $k_c(\tau)$ from Eq.~\eqref{eq:SNR_unity}; modes to its left are signal-dominated, to its right noise-dominated. As $\tau$ increases, $k_c$ moves from the highest resolved wavenumbers ($k_c = 190$ at $\tau = 1$), through the forcing scale ($k_c = 16$ at $\tau = 247$), to the largest scales ($k_c = 2$ at $\tau = 348$), and falls below $k = 1$ after $\tau = 378$. Bottom left: the closed-form crossover $k_c(\tau)$ (Eq.~\eqref{eq:kc_theory_closed}) for each scheduler power $\gamma$. Bottom right: the implied mode budget, the number of Fourier modes noised per forward step, $-dN_k/d\tau$ with $N_k = \pi k_c^2$.}
    \label{fig:crossover_comparison_spectrum_vs_k}
\end{figure}

The $k^{-\lambda_2}$ falloff above $k_f$ implies diminishing power in small-scale modes, so by Eq.~\eqref{eq:SNR_k_tau} they are the first driven below unit SNR in the forward noising process. Substituting Eq.~\eqref{eq:power_inertial_2d} into Eq.~\eqref{eq:SNR_unity} gives $k_c(\tau)$ in closed form (Eq.~\eqref{eq:kc_theory_closed}), the theoretical reference for our experiments. Worth noting, the crossover $k_c$ is defined in the continuous limit, whereas the DDPM operates in discrete $\tau$ steps. The per-step budget for a band is therefore set by how rapidly $k_c(\tau)$ traverses it within an experiment for a given $\gamma$ and $k_f$ (Fig.~\ref{fig:crossover_comparison_spectrum_vs_k}).

\subsection{Why the reverse process learns low to high $k$}

In the infinite model capacity limit the reverse process is the exact time-reversal of the forward process. A band $[k_1,k_2]$ driven below unit SNR over forward steps $[\tau_1,\tau_2]$ is restored over the reverse interval $[\tau_2,\tau_1]$. $k_c(\tau)$ plays a dual role in the forward noising and reverse reconstruction processes. In the forward direction, it is the mode cutoff above which signal is lost; in reverse it is the mode cutoff where signal below is restored (that is, spectrally consistent with the ground truth for unconditioned generation). In practice, this symmetry is broken by discretization of reconstruction steps and by network capacity. Each step reconstructs a finite band whose width is set by the local steepness of $\bar{\alpha}_\tau$. As mentioned before, the network also has finite capacity and an intrinsic low-frequency bias~\cite{rahaman2019spectral,wang2025analytical}. We characterize the band reconstructed at each step in this section and treat the network bias empirically in Section~\ref{sec:results}.

The loss of Eq.~\eqref{eq:ddpm_loss} corresponds, up to a $\tau$-dependent reweighting, to a sum of per-step ELBO terms~\cite{kingma2023understanding}, each penalizing the gap between the predicted reverse mean and the true forward posterior mean $\mu_\tau \equiv \mathbb{E}[x_{\tau-1}\mid x_\tau, x_0]$:
\begin{equation}
\label{eq:elbo_loss_step}
\mathcal{L}_\tau = \frac{1}{2\, \sigma_\tau^2} \, \left\| \mu_\theta(x_\tau, \tau) - \mu_\tau \right\|_2^2
= \frac{\beta_\tau^2}{2\, \sigma_\tau^2\, \alpha_\tau\, (1 - \bar{\alpha}_\tau)} \, \left\| \mathrm{NN}_\theta(x_\tau, \tau) - \varepsilon \right\|_2^2,
\end{equation}
where the second form follows from the noise parameterization~\cite{ho2020denoising}
\begin{equation*}
\mu_\theta(x_\tau, \tau) = \frac{1}{\sqrt{\alpha_\tau}} \left( x_\tau - \frac{\beta_\tau}{\sqrt{1-\bar{\alpha}_\tau}}\, \mathrm{NN}_\theta(x_\tau, \tau) \right).
\end{equation*}
The prefactor depends only on $\tau$ and the scheduler; all wavenumber dependence enters through the $L^2$ norm. To transfer this to spectral domain, we apply the discrete Parseval identity, which preserves the $L^2$ norm. On an $N$-point grid,
\begin{equation}
\label{eq:parseval}
\left\| \mu_\theta - \mu_\tau \right\|_2^2 = \sum_x |\mu_\theta(x) - \mu_\tau(x)|^2 = \frac{1}{N}\sum_k |\tilde{\mu}_\theta(k,\tau) - \tilde{\mu}_\tau(k)|^2,
\end{equation}
so the per-step loss in the Fourier domain reads
\begin{equation}
\label{eq:elbo_loss_fourier}
\mathcal{L}_\tau = \frac{1}{2\, \sigma_\tau^2\, N} \, \sum_k \left| \tilde{\mu}_\theta(k, \tau) - \tilde{\mu}_\tau(k) \right|^2.
\end{equation}
The prefactor multiplies all wavenumbers equally; any spectral preference must come from the target $\tilde{\mu}_\tau(k)$, whose closed form is
\begin{equation}
\label{eq:posterior_mean_fourier}
\tilde{\mu}_\tau(k) = \frac{\sqrt{\bar{\alpha}_{\tau-1}}\, \beta_\tau}{1 - \bar{\alpha}_\tau} \, \tilde{x}_0(k) + \frac{\sqrt{\alpha_\tau}\, (1 - \bar{\alpha}_{\tau-1})}{1 - \bar{\alpha}_\tau} \, \tilde{x}_\tau(k).
\end{equation}
$\tilde{x}_\tau(k)$ carries the noised spectrum of Eq.~\eqref{eq:spectrum_decomposition}, signal-dominated for $k < k_c(\tau)$ and noise-dominated for $k > k_c(\tau)$. Notice that the two coefficients depend only on $\tau$. Early in the reverse process (noise-dominated, large $\tau$, $\bar{\alpha}_\tau \to 0$) the second coefficient approaches $\sqrt{\alpha_\tau}$ while the first vanishes, so $\tilde{\mu}_\tau(k) \approx \sqrt{\alpha_\tau}\,\tilde{x}_\tau(k)$. The target alone does not fix which modes the loss can reduce. Modes far above $k_c(\tau)$ are noise-dominated, and their optimal prediction follows from $\tilde{x}_\tau$ alone. Modes far below $k_c(\tau)$ are signal-dominated and change little between adjacent steps until later into the reconstruction. What is learnable in each step is a \textit{band} of modes that lie between these limits.

For a Gaussian mode, the posterior variance of $\tilde{x}_0(k)$ given $\tilde{x}_\tau(k)$, relative to the prior variance $S_0(k)$, is $1/(1+s)$ with $s = \mathrm{SNR}(k,\tau)$ (Eq.~\eqref{eq:wiener_residual} of Section~\ref{sec:bands}, with $\tau_f$ replaced by $\tau$). Since $s$ depends on $\tau$ only through the $k$-independent factor $\bar{\alpha}_\tau/(1-\bar{\alpha}_\tau)$, its change per step is
\begin{equation}
\label{eq:info_gain}
\frac{\partial}{\partial \tau}\,\frac{1}{1+s} = -\,\frac{s}{(1+s)^2}\,\frac{d}{d\tau}\ln\frac{\bar{\alpha}_\tau}{1-\bar{\alpha}_\tau}.
\end{equation}
The logarithmic derivative is independent of wavenumber mode, and the factor $s/(1+s)^2$ is maximized at $s = 1$. The change in posterior variance per step is therefore largest at $k = k_c(\tau)$, and each reverse-step signal reconstruction is done on a band centered on $k_c(\tau)$. As $\tau$ decreases and $k_c(\tau)$ migrates upward, higher wavenumbers enter this band and become learnable, so the model reconstructs the spectrum from low to high $k$ following the rise of $k_c(\tau)$. This has direct implication on the reconstructive ability of the DDPM at specific wavenumber modes. When the scheduler is aggressive, $k_c(\tau)$ crosses the steep $k^{-\lambda_2}$ range in few steps, reducing the denoising reconstruction budget for those modes, an effect tested empirically in Section~\ref{sec:results}.

\section{Data and Methods}
\label{sec:methods}

\subsection{2-D turbulence dataset}
\label{sec:dataset}

Ground-truth data are generated by direct numerical simulation of the 2-D Navier--Stokes equations in vorticity form using the open-source pseudospectral solver \texttt{py2d}~\cite{py2d}\footnote{\url{https://github.com/envfluids/py2d}}. Simulations use a $512 \times 512$ doubly periodic grid at Reynolds number $\mathrm{Re} = 10{,}000$, viscosity $\nu = 1/\mathrm{Re} = 10^{-4}$, linear drag with coefficient $0.1$, and a steady deterministic forcing $\propto k\,[\cos(k r_1) + \cos(k r_2)]$ at each forcing wavenumber $k$, with $(r_1, r_2)$ the spatial coordinates. We sweep $k_f \in \{2, 4, 8, [8,16], 16, 25, 32\}$, where $[8,16]$ denotes simultaneous forcing at the two wavenumbers $8$ and $16$, and train an independent DDPM for each. The viscosity and drag coefficient are confirmed from the stationary energy and enstrophy budgets of the saved fields. Each simulation is integrated with time step $5 \times 10^{-5}$, and $10097$ vorticity snapshots are saved at intervals of $0.01$. The flow reaches a statistically stationary state, with spectral ranges below and above the forcing scale for every forcing except $k_f = 2$, which leaves no resolved range below $k_f$. Over the training snapshots of Section~\ref{sec:training} the trends of the domain-averaged energy and enstrophy stay within $10\%$ for every forcing, and $k_f = 2$ has the largest fluctuations, with relative standard deviations of $0.27$ for energy and $0.32$ for enstrophy (Fig.~\ref{fig:S_stationarity}). The reduced spectrum of the stationary state is modeled by Eq.~\eqref{eq:power_inertial_2d}.

To place models at different $k_f$ on equal footing with respect to the diffusion noise floor, each batch of snapshots is normalized to zero mean and unit variance and multiplied by a constant $c$, chosen so that the peak of the 1-D amplitude spectrum of the first ten simulation snapshots is half the amplitude of unit-variance Gaussian noise passed through the same reduction ($c = 0.067$--$0.069$). The first ten snapshots precede the stationary state, so the stationary spectral peak lies at $0.20$--$0.58$ of the noise amplitude, decreasing with $k_f$, and equals one half only at $k_f = 4$. In power, the noise floor is $3$--$24$ times the stationary spectral peak. This standardization places every spectrum below the noise floor, so the SNR analysis of Section~\ref{sec:theory} applies to all forcings in the same regime. It also sets the late-$\tau$ truncation of the empirical $k_c$ curves in Section~\ref{sec:results}. Beyond a certain $\tau$ step dependent on each experiment, the noised power exceeds twice the data power at every $k$, and the crossing operator of Eq.~\eqref{eq:crossing_operator} returns no crossing. For $\gamma = 2$ this step lies between $\tau \approx 180$ ($k_f = 32$) and $\tau \approx 540$ ($k_f = 2$), and the no-crossing window extends to $\tau_f$. 

\subsection{DDPM architecture and training}
\label{sec:training}

The denoising network for each $\gamma$ and $k_f$ experiment is a 2-D U-Net with single-channel input and output, four down- and four up-sampling stages at width $128$, and a $128$-dimensional sinusoidal timestep embedding injected at every stage, resulting in $3{,}907{,}073$ trainable parameters. Each DDPM is trained to predict the noise $\varepsilon$ from $x_\tau$ under the standard parameterization of Eq.~\eqref{eq:ddpm_loss}, with a pure spatial MSE objective. No spectral loss term is included, and thus any wavenumber dependent learning behavior reported is emergent from the diffusion framework rather than imposed by the objective. Diffusion steps in the experiments are sampled uniformly during training, $\tau \sim \mathrm{Uniform}\{1, \dots, \tau_f\}$, so each step receives equal weight in expectation. Training uses AdamW with learning rate $10^{-4}$ on $8297$ snapshots in batches of $10$ for $100$ epochs per configuration. Sampling starts from noise $x_{\tau_f} \sim \mathcal{N}(0, I)$, and reconstruction uses the reverse variance $\sigma_\tau^2 = \beta_\tau$. 20 seed samples are generated for each configuration to obtain statistics. Ground-truth statistics are computed from $40$ snapshots, of which the first $20$ are used to compute the ground-truth spectra.

\subsection{Noise scheduler and model sweep}
\label{sec:sweep}

We use the power-law scheduler of Eq.~\eqref{eq:power_scheduler}. Parameters chosen are $\beta_s = 10^{-4}$ and $\tau_f = 1000$, and we vary the exponent over $\gamma \in \{2, 4, 6, 8\}$, from aggressive ($\gamma=2$) to gentle ($\gamma=8$) schedules. The final value $\beta_f$ is set separately for each $\gamma$, $\beta_f = 0.0204$, $0.0338$, $0.0470$, and $0.0602$ for $\gamma = 2, 4, 6, 8$, so that the cumulative schedule ends at $\bar{\alpha}_{\tau_f} \approx 1.0 \times 10^{-3}$ for every $\gamma$, matched to within $1.1\%$. With a single $\beta_f$, the gentler schedules would retain more signal at $\tau_f$, which is why the $\beta_f$ is varied. This residual signal in the full forward noising process would create a mismatch between training and sampling~\cite{lin2024common} and a confound in comparisons across $\gamma$. Combined with the seven forcings, this yields a $4 \times 7 = 28$ model sweep.

\subsection{Spectral diagnostics}
\label{sec:diagnostics}

Power spectra are computed by a 1-D reduction of the vorticity fields. A real fast Fourier transform (FFT) is taken along one axis, and its magnitude is averaged over the orthogonal axis and over samples, giving a 1-D amplitude spectrum on $k = 0, \dots, 254$ ($k_{\max} = 254$). The power spectrum is the square of this mean amplitude up to a constant. For each $(k_f, \gamma)$ we compute four $k_c$ curves. The \textbf{theoretical} $k_c(\tau)$ substitutes the fitted piecewise model of Eq.~\eqref{eq:power_inertial_2d} into the unit-SNR condition of Eq.~\eqref{eq:SNR_unity} given $\bar{\alpha}_\tau$, and is the analytic reference of Fig.~\ref{fig:crossover_comparison_spectrum_vs_k}. The \textbf{calibrated theoretical} $k_c(\tau)$ is defined in Eq.~\eqref{eq:kc_calibrated}. The \textbf{empirical forward} $k_c(\tau)$ is computed from ground-truth samples noised via Eq.~\eqref{eq:closed_form_noising}, and the \textbf{empirical reverse} $k_c(\tau)$ from the partially reconstructed field at each reverse step. Section~\ref{sec:results} compares the last three.

The 1-D reduction preserves the power-law slopes of the shell-integrated spectrum, which justifies fitting Eq.~\eqref{eq:power_inertial_2d} to the reduced spectrum directly. For a statistically isotropic 2-D field with radial power spectral density $\Phi(\kappa)$, $\kappa = |\mathbf{k}|$, the azimuthally integrated spectrum is $E(\kappa) = 2\pi \kappa\, \Phi(\kappa)$, and the 1-D power spectrum obtained by transforming along one axis and averaging power over the other is the transverse marginal
\begin{equation}
\label{eq:oned_reduction}
S_{\mathrm{1D}}(k_x) = \int_{-\infty}^{\infty} \Phi\!\left(\sqrt{k_x^2 + k_y^2}\,\right) dk_y.
\end{equation}
If $E(\kappa) = C\, \kappa^{-p}$ with $p > 0$, then $\Phi(\kappa) = (C/2\pi)\, \kappa^{-p-1}$, and the substitution $k_y = k_x u$ gives
\begin{equation}
\label{eq:oned_powerlaw}
S_{\mathrm{1D}}(k_x)
= \frac{C}{2\pi}\, k_x^{-p} \int_{-\infty}^{\infty} \left(1 + u^2\right)^{-(p+1)/2} du
= \frac{C}{2\pi}\, \frac{\sqrt{\pi}\, \Gamma(p/2)}{\Gamma\!\left((p+1)/2\right)}\, k_x^{-p},
\end{equation}
a power law with the same exponent; the integral converges for $p > 0$. The reduction therefore maps each decaying power law in 2-D to a 1-D power law with unchanged slope. This is consistent with the fitted $\lambda_2$, which agrees between the 1-D and radial spectra to within $0.1$ for $k_f = 8$--$25$ and within $0.3$ for every forcing (Fig.~\ref{fig:S_spectra}). The branch slopes for each regime are recovered away from $k_f$. For a rising branch ($p < 0$) the integral is dominated by the break rather than by a local power law, consistent with a 1-D low-$k$ branch that decays slightly while the radial low-$k$ branch rises, approximately as $k^{1.0}$ for the single-wavenumber forcings $k_f \geq 8$ and as $k^{0.34}$ for $k_f = [8,16]$ (Fig.~\ref{fig:S_spectra}). The amplitude spectrum used in practice scales as $S_{\mathrm{1D}}^{1/2}$ up to a $k$-independent factor for fields whose normalized magnitude statistics do not vary with $k$, so fitted amplitude slopes are half the power slopes.

The per-mode spectrum entering Eqs.~\eqref{eq:spectrum_decomposition}--\eqref{eq:SNR_unity} is $\Phi$, not $S_{\mathrm{1D}}$. On a decaying branch, $\Phi(k) \propto k^{-p-1}$ falls one power of $k$ faster than $S_{\mathrm{1D}}(k) \propto k^{-p}$. On the grid, the 1-D reduction averages power over the $N_y = 512$ transverse wavenumbers for data and noise alike, so $P_{\mathrm{data}}/P_{\mathrm{noise}}$ is the transverse average of the per-mode signal power in units of the per-mode noise power, and the SNR evaluated on it is the transverse average of the per-mode SNR. By Eq.~\eqref{eq:oned_powerlaw}, the per-mode SNR of the modes with $|\mathbf{k}| \approx k_x$ exceeds this average by about $N_y/(I_p\, k_x)$, where $I_p = \sqrt{\pi}\,\Gamma(p/2)/\Gamma((p+1)/2)$ is the integral in Eq.~\eqref{eq:oned_powerlaw} ($I_p = 2$ for $p = 2$). The gap is largest at low $k$ and is about $100$--$270$ near the spectral peak. The 1-D crossover therefore lies below the per-mode crossover at every $\tau$ and reaches the largest scales earlier in the forward process. The crossover comparisons of Section~\ref{sec:results} use the 1-D quantity for theory and experiment and do not depend on this choice. The per-mode argument of Section~\ref{sec:theory} and the linear reference of Section~\ref{sec:bands} hold per mode, so their application to the 1-D quantities is approximate.

The calibrated, empirical forward, and empirical reverse curves share a single crossover discovery process applied to the amplitude ratio, so that theory and measurement are compared on identical terms. Let $A_{\mathrm{noised}}(\tau, k)$ be the amplitude spectrum of the noised or reconstructed field and $A_{\mathrm{true}}(k) = \sqrt{P_{\mathrm{data}}(k)}$ the clean data amplitude, where $P_{\mathrm{data}}(k)$ is the measured data power spectrum. The amplitude spectra $A_{\mathrm{noised}}$ and $A_{\mathrm{true}}$ are functions of wavenumber and are distinct from the scalar spectral amplitude $A$ of Eq.~\eqref{eq:power_inertial_2d}.

In these experiments, a mode is considered noise-dominated when its noised amplitude exceeds the clean amplitude by a factor $\sqrt{2}$, and the crossover is the lower edge of the interval of noise-dominated wavenumbers that ends at $k_{\max}$,
\begin{equation}
\label{eq:crossing_operator}
k_c(\tau) = \min\left\{\, k : \frac{A_{\mathrm{noised}}(\tau, k')}{A_{\mathrm{true}}(k')} \geq \sqrt{2} \ \text{for all}\ k' \geq k \,\right\}.
\end{equation}
The $\sqrt{2}$ threshold is the amplitude form of a power doubling. The condition $A_{\mathrm{noised}} = \sqrt{2}\,A_{\mathrm{true}}$ is equivalent to $P_{\mathrm{noised}} = 2\,P_{\mathrm{data}}$, the point at which added noise has inflated the mode's power to twice its clean value. This matches the unit-SNR condition of Eq.~\eqref{eq:SNR_unity} in the low-noise limit $\bar{\alpha}_\tau \to 1$ and serves as a robust detection criterion at larger $\tau$. In practice, due to a partially noisy reconstruction spectrum and stochastic nature of DDPM, the ratio is smoothed with a three-point moving average with replicated edge values, the crossing is located by linear interpolation, and the result is edge-clamped to $k_{\max}$ when the ratio is below $\sqrt{2}$ at $k_{\max}$ (the high-$k$ end is signal-dominated) or to $0$ when it exceeds $\sqrt{2}$ everywhere (all modes noise-dominated). Because the 1-D vorticity spectrum is nearly flat below $k_f$, the noise-dominated set of modes may not be a consecutive single interval. A second noise-dominated wavenumber mode interval can appear at low $k$, separated from the high-$k$ run by signal-dominated wavenumbers near the forcing scale. Such low-$k$ noise intervals occur in the calibrated curves of $24$ of the $28$ models, and Eq.~\eqref{eq:crossing_operator} excludes them from $k_c$. Relative to the first crossing, the calibrated $k_c$ changes by at most $3$ wavenumbers for $k_f \leq 16$, by $6$ at $k_f = 25$, and by $49$ at $k_f = 32$, where the low-$k$ noise region spans $k = 3$--$30$. A curve is therefore always produced, even where $k_c(\tau)$ is not strictly monotonic in $\tau$. Values clamped to $0$ do not appear on the logarithmic axes of Figs.~\ref{fig:combined_power_2} and~\ref{fig:comparison_snr_power_sampleSnr}, so the plotted curves terminate short of $\tau_f$.

The theoretical $k_c(\tau)$ uses the fitted model spectrum of Eq.~\eqref{eq:power_inertial_2d}, with per-forcing $(A, \lambda_1, \lambda_2)$, and a bare dimensionless floor $(1-\bar{\alpha}_\tau)$. Solving Eq.~\eqref{eq:SNR_unity} on the relevant power-law branch of Eq.~\eqref{eq:power_inertial_2d} gives it in closed form,
\begin{equation}
\label{eq:kc_theory_closed}
k_c(\tau) =
\begin{cases}
\left(\dfrac{A\,\bar{\alpha}_\tau}{1-\bar{\alpha}_\tau}\right)^{1/\lambda_1}, & k_c(\tau) \leq k_f, \\[14pt]
\left(\dfrac{A\, k_f^{\lambda_2-\lambda_1}\,\bar{\alpha}_\tau}{1-\bar{\alpha}_\tau}\right)^{1/\lambda_2}, & k_c(\tau) > k_f,
\end{cases}
\end{equation}
the branch selected by whether the resulting crossover falls below or above $k_f$; the two branches agree at $k_c = k_f$ by the continuity of Eq.~\eqref{eq:power_inertial_2d}. The upper branch applies from $\tau = 1$ to a step between $106$ and $649$, depending on $(k_f, \gamma)$. For $k_f = 2$ and $4$, where $\lambda_1$ is not identified (Section~\ref{sec:theory}), only the upper branch is evaluated.
The theoretical curve shares the normalization of the measured spectra. However, they differ from the empirical curves in two ways, the fitted piecewise spectrum in place of the measured one and the unit-SNR condition in place of the $\sqrt{2}$ test of Eq.~\eqref{eq:crossing_operator}. The calibrated theoretical curve removes both differences. It substitutes the ideal model spectrum by the measured data spectrum $P_{\mathrm{data}}(k)$, dropping the amplitude, slopes, and forcing break of Eq.~\eqref{eq:power_inertial_2d}, and writes the floor as $(1-\bar{\alpha}_\tau)\,P_{\mathrm{noise}}(k)$, where $P_{\mathrm{noise}}(k)$ is a white field passed through the identical 1-D reduction. The crossing is then evaluated on the full variance-preserving mixture,
\begin{equation}
\label{eq:noised_spectrum_calibrated}
\widehat{P}_{\mathrm{noised}}(\tau, k) = \bar{\alpha}_\tau\, P_{\mathrm{data}}(k) + (1-\bar{\alpha}_\tau)\, P_{\mathrm{noise}}(k),
\end{equation}
the cross term vanishing over the noise ensemble. Applying the $\sqrt{2}$ rule of Eq.~\eqref{eq:crossing_operator} with $A_{\mathrm{noised}} = \sqrt{\widehat{P}_{\mathrm{noised}}}$ gives the working definition of the calibrated crossover,
\begin{equation}
\label{eq:kc_calibrated}
\begin{aligned}
k_c^{\mathrm{cal}}(\tau)
&= \min\left\{\, k : \widehat{P}_{\mathrm{noised}}(\tau, k') \geq 2\, P_{\mathrm{data}}(k') \ \text{for all}\ k' \geq k \,\right\} \\
&= \min\left\{\, k : \frac{P_{\mathrm{data}}(k')}{P_{\mathrm{noise}}(k')} \leq \frac{1-\bar{\alpha}_\tau}{2-\bar{\alpha}_\tau} \ \text{for all}\ k' \geq k \,\right\},
\end{aligned}
\end{equation}
so the calibrated crossing point satisfies $P_{\mathrm{data}}(k_c)/P_{\mathrm{noise}}(k_c) = (1-\bar{\alpha}_\tau)/(2-\bar{\alpha}_\tau)$. Because it shares the spectrum, floor, mixing, and $\sqrt{2}$ test with the empirical forward curve, the calibrated theory applies the wavenumber crossing operator to the expected noised spectrum. Therefore this theoretically derived wavenumber crossing can be compared directly with the empirical measurements.

This isolates the empirical reverse departure as the quantity of interest, rather than an artifact of the idealized spectrum, and is the comparison Section~\ref{sec:results} builds on. The calibrated theory $k_c(\tau)$ appears next to the empirical forward and reverse curves in column 3 of Fig.~\ref{fig:combined_power_2} and column 1 of Fig.~\ref{fig:comparison_snr_power_sampleSnr}.

The normalized spectral error is the per-wavenumber relative difference between the amplitude spectra of the reconstruction and the ground truth,
\begin{equation}
\label{eq:norm_err}
\mathrm{Err}(k, \tau) = \frac{\left| A_{\mathrm{recon}}(\tau, k) - A_{\mathrm{true}}(k) \right|}{A_{\mathrm{true}}(k)},
\end{equation}
where $A_{\mathrm{recon}}(\tau, k)$ is the amplitude spectrum of the reconstruction at reverse step $\tau$ averaged over the $20$ sampling seeds, and $A_{\mathrm{true}}(k)$ is computed from the ground-truth snapshots of Section~\ref{sec:training}.

\subsection{Band decomposition and linear reference}
\label{sec:bands}

To compute band-interval statistics, we partition the wavenumber axis into four regimes relative to the forcing scale. With $\delta = \max(2,\, 0.2\,k_f)$ and a fixed dissipative cutoff $k_{\mathrm{cut}} = 80$, the regimes are the low-$k$ range $k < k_f - \delta$, the forcing band $|k - k_f| \leq \delta$, the inertial range $k_f + \delta < k < k_{\mathrm{cut}}$, and the dissipative range $k \geq k_{\mathrm{cut}}$. For $k_f = [8,16]$ the regimes use $k_f = 16$. For $k_f = 2$, $\delta = 2$ and the low-$k$ range is empty. The high-$k$ band of Section~\ref{subsec:bandpdf} is the union of the inertial and dissipative ranges, $k > k_f + \delta$.

\begin{figure}[H]
    \centering
    \includegraphics[width=\textwidth]{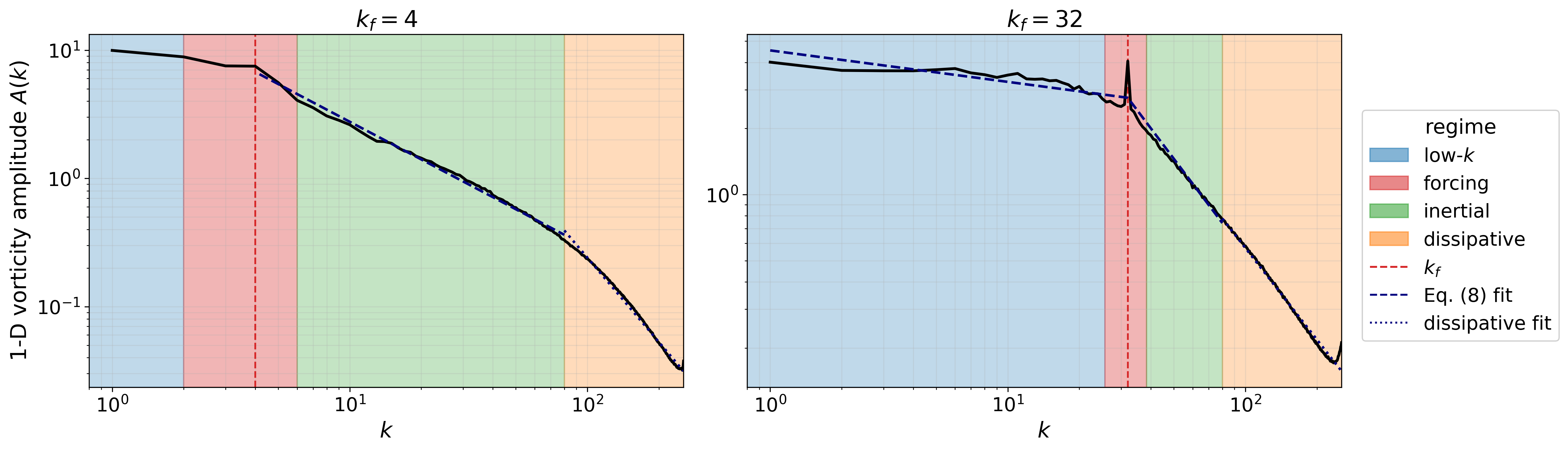}
    \caption{Measured 1-D vorticity amplitude spectra $A_{\mathrm{true}}(k) = P_{\mathrm{data}}(k)^{1/2}$ at $k_f = 4$ (left) and $k_f = 32$ (right), with the fit of Eq.~\eqref{eq:power_inertial_2d} (blue dashed), a separate power-law fit to the dissipative range (dotted), the wavenumber regimes of Section~\ref{sec:bands} shaded, and $k_f$ marked (red dashed). The same regime colors key the scatter of Figs.~\ref{fig:wiener_budget} and~\ref{fig:wiener_budget_highk}.}
    \label{fig:spectrum_regimes}
\end{figure}

Figure~\ref{fig:spectrum_regimes} shows the measured vorticity amplitude spectra at $k_f = 4$ and $k_f = 32$ with the regimes shaded, together with the fit of Eq.~\eqref{eq:power_inertial_2d} and a separate power-law fit to the dissipative range, which does not enter Eq.~\eqref{eq:power_inertial_2d}; the same regime colors key the scatter of Figs.~\ref{fig:wiener_budget} and~\ref{fig:wiener_budget_highk}.

The reverse process is an iterative estimator of a sample from the underlying valid turbulence distribution from noise. To measure what iteration contributes, we compare the final error of the network against the best single-pass linear estimator applied at the terminal noise level. For a single Fourier mode, the terminal observation is $\tilde{x}_{\tau_f}(k) = \sqrt{\bar{\alpha}_{\tau_f}}\,\tilde{x}_0(k) + \sqrt{1-\bar{\alpha}_{\tau_f}}\,\tilde{\varepsilon}(k)$, with $\tilde{x}_0(k)$ zero-mean of variance $S_0(k)$ and $\tilde{\varepsilon}(k)$ of unit variance, independent of $\tilde{x}_0$. Treating both as Gaussian, the minimum-mean-square estimate of $\tilde{x}_0$ given $\tilde{x}_{\tau_f}$ is the conditional mean, the Wiener filter,
\begin{equation}
\label{eq:wiener_filter}
\hat{x}_0(k)
= \frac{\mathrm{Cov}\!\left(\tilde{x}_0, \tilde{x}_{\tau_f}\right)}{\mathrm{Var}\!\left(\tilde{x}_{\tau_f}\right)}\, \tilde{x}_{\tau_f}(k)
= \frac{\sqrt{\bar{\alpha}_{\tau_f}}\, S_0(k)}{\bar{\alpha}_{\tau_f}\, S_0(k) + 1 - \bar{\alpha}_{\tau_f}}\, \tilde{x}_{\tau_f}(k),
\end{equation}
using $\mathrm{Cov}(\tilde{x}_0, \tilde{x}_{\tau_f}) = \sqrt{\bar{\alpha}_{\tau_f}}\, S_0(k)$ and $\mathrm{Var}(\tilde{x}_{\tau_f}) = \bar{\alpha}_{\tau_f}\, S_0(k) + 1 - \bar{\alpha}_{\tau_f}$ from Eq.~\eqref{eq:spectrum_decomposition}. The residual variance follows from the Gaussian conditional-variance identity,
\begin{align}
\label{eq:wiener_residual}
\mathbb{E}\!\left[\left|\tilde{x}_0(k) - \hat{x}_0(k)\right|^2\right]
&= S_0(k) - \frac{\mathrm{Cov}\!\left(\tilde{x}_0, \tilde{x}_{\tau_f}\right)^2}{\mathrm{Var}\!\left(\tilde{x}_{\tau_f}\right)}
= S_0(k) - \frac{\bar{\alpha}_{\tau_f}\, S_0(k)^2}{\bar{\alpha}_{\tau_f}\, S_0(k) + 1 - \bar{\alpha}_{\tau_f}} \nonumber \\
&= \frac{S_0(k)\left(1 - \bar{\alpha}_{\tau_f}\right)}{\bar{\alpha}_{\tau_f}\, S_0(k) + 1 - \bar{\alpha}_{\tau_f}}
= \frac{S_0(k)}{1 + \mathrm{SNR}(k, \tau_f)},
\end{align}
with $\mathrm{SNR}$ as in Eq.~\eqref{eq:SNR_k_tau}. The network error of Eq.~\eqref{eq:norm_err} is a spectral statistic of unconditional samples rather than a pointwise error, so the reference is measured in the same way, through the power spectrum of the Wiener estimate. The estimate shrinks power toward zero. Its expected power spectrum is
\begin{equation}
\label{eq:wiener_power}
\mathbb{E}\!\left[|\hat{x}_0(k)|^2\right]
= \frac{\mathrm{Cov}\!\left(\tilde{x}_0, \tilde{x}_{\tau_f}\right)^2}{\mathrm{Var}\!\left(\tilde{x}_{\tau_f}\right)}
= \frac{\bar{\alpha}_{\tau_f}\, S_0(k)^2}{\bar{\alpha}_{\tau_f}\, S_0(k) + 1 - \bar{\alpha}_{\tau_f}}
= S_0(k)\, \frac{\mathrm{SNR}(k, \tau_f)}{1 + \mathrm{SNR}(k, \tau_f)},
\end{equation}
and the normalized spectral error of Eq.~\eqref{eq:norm_err} applied to the amplitude of this estimate, $\mathbb{E}[|\hat{x}_0(k)|^2]^{1/2}$, is
\begin{equation}
\label{eq:err_lin}
\mathrm{Err}_{\mathrm{lin}}(k)
= \frac{\left| \mathbb{E}\!\left[|\hat{x}_0(k)|^2\right]^{1/2} - S_0(k)^{1/2} \right|}{S_0(k)^{1/2}}
= 1 - \left( \frac{\mathrm{SNR}(k, \tau_f)}{1 + \mathrm{SNR}(k, \tau_f)} \right)^{1/2}.
\end{equation}
For Gaussian statistics the mean amplitude used in Eq.~\eqref{eq:norm_err} is proportional to the root-mean-square amplitude with a $k$-independent factor, so the two amplitude conventions give the same relative error. $\mathrm{Err}_{\mathrm{lin}}$ is the spectral error of the best linear estimate of $x_0$ from the terminal observation, with no iteration. With the relative residual variance $v = 1/(1 + \mathrm{SNR}(k, \tau_f))$ of Eq.~\eqref{eq:wiener_residual}, the estimate recovers the fraction $1 - v$ of the power and $\mathrm{Err}_{\mathrm{lin}} = 1 - (1 - v)^{1/2}$. Where $\mathrm{SNR}(k, \tau_f) \ll 1$, $\mathrm{Err}_{\mathrm{lin}} \approx 1$. A single linear step from the terminal state then recovers almost no power, and the ratio $\mathrm{Err}_{\mathrm{net}}/\mathrm{Err}_{\mathrm{lin}}$ approaches the raw network error. We evaluate $\mathrm{SNR}(k, \tau_f) = \bar{\alpha}_{\tau_f} P_{\mathrm{data}}(k)/\big((1-\bar{\alpha}_{\tau_f}) P_{\mathrm{noise}}(k)\big)$ in the same 1-D reduction as the network error, with the measured spectrum. Under the normalization of Section~\ref{sec:dataset} this gives $\mathrm{Err}_{\mathrm{lin}} \geq 0.98$ at every $k$. This argument holds across modes, and the average underestimates the per-mode SNR (Section~\ref{sec:diagnostics}). Therefore, this $\mathrm{Err}_{\mathrm{lin}}$ is an upper bound on the per-mode linear reference. We calculate the per-mode terminal SNR to be $0.009$--$0.064$ near the spectral peak and smaller elsewhere, so the per-mode $\mathrm{Err}_{\mathrm{lin}}$ is at least $0.75$ at every $k$ and the ratio $\mathrm{Err}_{\mathrm{net}}/\mathrm{Err}_{\mathrm{lin}}$ changes by less than a factor of $1.35$. The paired comparison of Section~\ref{subsec:wiener} does not depend on this choice, because $\mathrm{Err}_{\mathrm{lin}}$ is the same for every $\gamma$ at fixed $k$ under either definition. Because $\bar{\alpha}_{\tau_f}$ is matched across schedulers (Section~\ref{sec:sweep}), $\mathrm{Err}_{\mathrm{lin}}$ depends on $k$ through $P_{\mathrm{data}}(k)$ but not on $\gamma$.

The network error entering the comparison is the final normalized error of Eq.~\eqref{eq:norm_err}, $\mathrm{Err}_{\mathrm{net}}(k) \equiv \mathrm{Err}(k, \tau{=}0)$.

The wavenumber step budget is computed using the calibrated crossover. The continuous budget $\Delta\tau(k)$ is the number of reverse steps during which $k_c^{\mathrm{cal}}(\tau)$ lies within a unit wavenumber interval centered on $k$. This ratio approximates $|d\tau/dk_c|$ along the calibrated trajectory. The trajectory is taken to be piecewise linear between consecutive steps, and each step contributes the reciprocal of the change in $k_c^{\mathrm{cal}}$ over that step. Wavenumbers in the dissipative small-scale regime receive low sub-step budgets, $\Delta\tau(k) \approx 0.01$--$0.25$ (5th to 95th percentiles), indicating that the reverse process reconstructs many high wavenumbers simultaneously in a single step. Band statistics, the kurtosis of Section~\ref{subsec:kurtosis}, and the budget comparison of Section~\ref{subsec:wiener} aggregate over the $20$ sampling seeds per configuration.

\section{Results}
\label{sec:results}

We address two key questions. First, does the theoretically derived crossover $k_c(\tau)$, evaluated on the measured spectrum through the calibrated operator of Eq.~\eqref{eq:kc_calibrated}, describe the empirical spectral reconstruction of trained DDPMs across turbulence forcings and noise schedules? Second, does the reverse-step budget the scheduler allocates to each band account for the structure of the reconstruction error? Sections~\ref{subsec:recon} and~\ref{subsec:budget} answer the first question positively. Sections~\ref{subsec:connect}--\ref{subsec:wiener} address the second, showing that the budget predicts where in the spectrum the error concentrates and the order in which bands are reconstructed. Section~\ref{subsec:wiener} tests how the error depends on the budget, within a schedule and at fixed wavenumber across schedulers. Section~\ref{subsec:design} describes the process to invert the unit-SNR condition into a scheduler construction.

\subsection{Spectral reconstruction across forcings and schedulers}
\label{subsec:recon}

\begin{figure}[H]
    \centering
    \includegraphics[width=\textwidth]{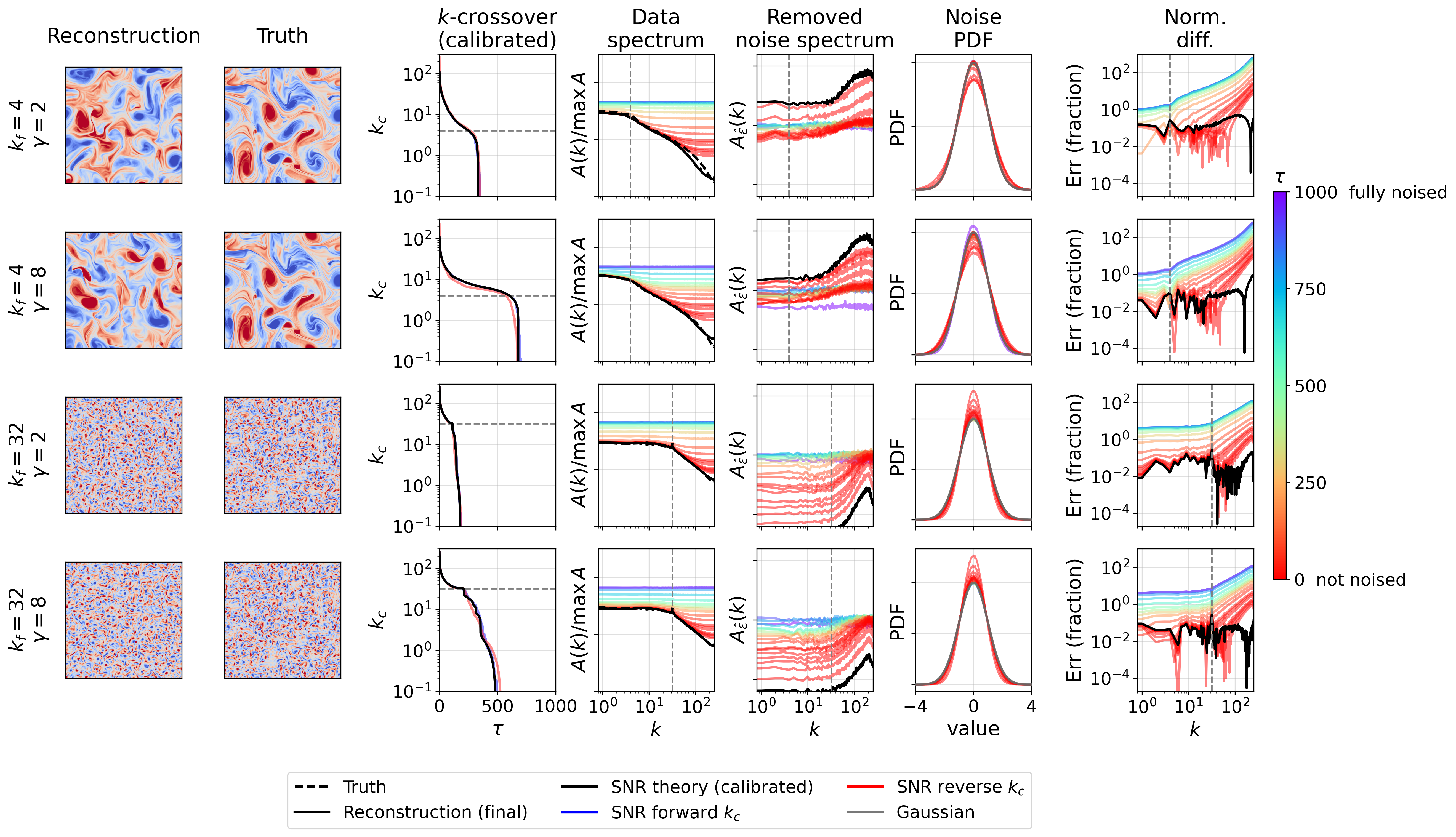}
    \caption{Reconstruction diagnostics at the corners of the sweep. Rows: $(k_f, \gamma) = (4, 2)$, $(4, 8)$, $(32, 2)$, $(32, 8)$. Columns 1--2: representative reconstructed and ground-truth vorticity fields. Column 3: calibrated crossover $k_c(\tau)$ (Eq.~\eqref{eq:kc_calibrated}), including calibrated theory in black and empirical forward (blue) and empirical reverse (red); the horizontal dashed guide marks $k_f$. Column 4: data amplitude spectrum at each reverse step, with the final reconstruction in black and the ground truth dashed. Column 5: amplitude spectrum of the predicted noise $\hat{\varepsilon}$ removed at each reverse step. Column 6: pixel PDF of the predicted noise at each reverse step against a unit Gaussian (gray). Column 7: normalized spectral error (Eq.~\eqref{eq:norm_err}), as a fraction, with the final-step error in black. The reverse-step color scale runs from $\tau = 1000$ (fully noised, purple) to $\tau = 0$ (not noised, red); vertical dashed guides mark $k_f$ in the spectrum and error panels. The final-step error grows above $k_f$. At $k_f = 4$ it is largest under $\gamma = 2$. The empirical $k_c(\tau)$ terminates short of $\tau_f$ by construction (Section~\ref{sec:dataset}); see Fig.~\ref{fig:comparison_snr_power_sampleSnr}.}
    \label{fig:combined_power_2}
\end{figure}

Figure~\ref{fig:combined_power_2} presents the reconstruction diagnostic at the four corners of the sweep, $(k_f, \gamma) \in \{4, 32\} \times \{2, 8\}$.

Qualitatively (columns 1--2), the model reproduces the characteristic length scales of the turbulence. Small $k_f$ yields large coherent vortices; large $k_f$ yields fine-grained isotropic structure. Because the models are unconditioned and seeded only from pure noise, reconstructions are \textit{not} expected to match any ground truth pixel to pixel. Thus, metrics such as the root-mean-square error and grid-space correlation do not apply. The relevant comparisons are statistical and spectral. The empirical forward $k_c(\tau)$ (column 3) follows the calibrated theoretical curve, confirming that the decomposition of Eq.~\eqref{eq:spectrum_decomposition} holds empirically.

The data-spectrum traces (column 4) show reconstruction from low $k$ outward as the reverse process advances, which is predicted by time-reversal of the forward noising process of Section~\ref{sec:theory}. The removed noise spectra (column 5) give another description, showing the amount of noise the DDPM predicts to remove from the vorticity field at each step. The predicted noise is spectrally flat at early reverse steps, when the target is dominated by the white floor, and develops structure concentrated above $k_f$ at late steps, when the model must separate small-scale signal from noise. Above $k_f$, the root-mean-square deviation of its log amplitude from a flat spectrum grows from $0.01$--$0.08$ at the first reverse step to $0.17$--$0.25$ at the final step in all four corners.

The final reconstruction agrees with ground truth to within $6$--$16\%$ over the inverse-cascade range $k < k_f$ in the four corner configurations. The pixel probability density functions (PDFs) of the predicted noise (column 6) stay close to a unit Gaussian throughout, so the systematic errors identified in the remainder of this section are invisible in the marginal statistics and appear only in their spectral structure.

The normalized spectral error (column 7) shows a key feature of the reconstruction process. The error rises for $k > k_f$ and is flat or weakly varying for $k < k_f$. The error above and below $k_f$ depends on both the forcing and the schedule used. At $k_f = 4$ the median reconstruction error over $k = 1$--$200$ is $0.34$ under $\gamma = 2$ and $0.07$--$0.10$ under $\gamma = 4$, $6$, and $8$. At $k_f = 32$ the error above $k_f$ is about $4$ to $7$ times smaller than at $k_f = 4$ over the common range $k > 38.4$. Across the full sweep (Fig.~\ref{fig:S_sweep}) the high-$k$ error does \textit{not} decrease monotonically with $\gamma$. It decreases monotonically for one of the seven forcings, and at $k_f = 2$ it increases with $\gamma$. A gentler scheduler dedicates more reverse steps to the wavenumbers near the forcing scale (Section~\ref{subsec:budget}), and Section~\ref{subsec:wiener} tests how the error depends on those steps at fixed wavenumber.

\subsection{The $k_c(\tau)$ budget across schedulers}
\label{subsec:budget}

\begin{figure}[H]
    \centering
    \includegraphics[width=\textwidth]{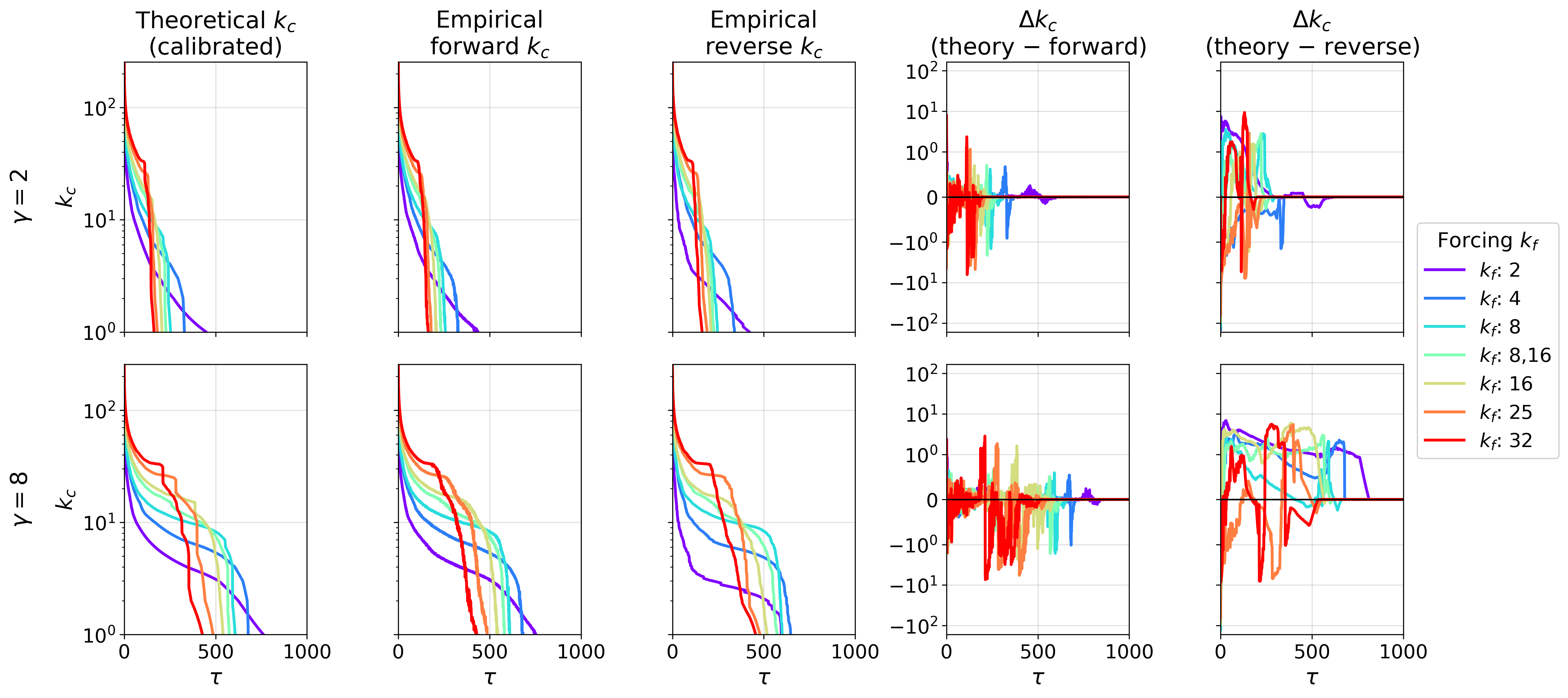}
    \caption{Calibrated theoretical and empirical crossover trajectories and their differences. Rows: $\gamma = 2$ (top) and $\gamma = 8$ (bottom); one curve per forcing $k_f \in \{2, 4, 8, [8,16], 16, 25, 32\}$. Columns 1--3: calibrated theoretical $k_c(\tau)$ (Eq.~\eqref{eq:kc_calibrated}), empirical forward $k_c(\tau)$ from the noised data spectrum, and empirical reverse $k_c(\tau)$ from the reconstructed spectrum. Columns 4--5: differences $\Delta k_c$, theory minus forward and theory minus reverse, on a shared symlog axis (linear within $|\Delta k_c| < 1$). Increasing $\gamma$ flattens and lengthens the trajectories, allocating more steps to the wavenumbers near the forcing scale. The empirical curves terminate short of $\tau_f$ because, under the normalization of Section~\ref{sec:dataset}, no crossing exists over a finite late-$\tau$ window (Section~\ref{sec:diagnostics}).}
    \label{fig:comparison_snr_power_sampleSnr}
\end{figure}

Figure~\ref{fig:comparison_snr_power_sampleSnr} isolates the $k_c(\tau)$ trajectories at the two scheduler extremes, $\gamma = 2$ and $\gamma = 8$, comparing the calibrated theoretical curve (Eq.~\eqref{eq:kc_calibrated}) against the empirical forward and reverse curves for every forcing, together with the theory-minus-empirical differences.

The shape of the theoretical $k_c(\tau)$ depends on $\gamma$ (column 1). Under $\gamma = 2$, $\bar{\alpha}_\tau$ collapses early, so $k_c(\tau)$ descends from the highest wavenumbers to the forcing scale within the first few hundred steps and spends the remaining steps in the shallow low-$k$ region. Under $\gamma = 8$ the descent is more uniform and a larger fraction of the budget is spent in the steep $k^{-\lambda_2}$ range near the forcing scale. Since the network learns each band over the steps where $k_c$ traverses it for a given scheduler, the scheduler power sets the per-band reverse-step budget for a specific forcing spectrum.

The empirical curves test this theory of spectral reconstruction, and the difference columns quantify the agreement. The empirical forward $k_c(\tau)$ (column 2) tracks the calibrated prediction to within a few wavenumbers while the crossover is above $k_f$, and to within one wavenumber thereafter, with no persistent sign to the deviation (column 4). The empirical reverse $k_c(\tau)$ (column 3) tracks the forward trajectory over its domain with larger deviations (column 5), reaching order $10$ wavenumbers at small $\tau$. At $\gamma = 8$ the median difference in column 5 over the middle of the trajectory is positive for six of the seven forcings, by $0.3$--$1.9$ wavenumbers, and slightly negative at $k_f = 25$. The empirical reverse crossover lies below the theory for most forcings. At a given $\tau$, the DDPM reverse process has recovered fewer high-wavenumber modes than the forward process had destroyed at the same step. This discrepancy is consistent with the high-wavenumber error seen in the final reconstruction in Section~\ref{subsec:recon}.

Both empirical curves stop short of $\tau_f$, which is expected. Under the normalization described in Section~\ref{sec:dataset}, the noised power exceeds twice the data power at every $k$ over a finite late-$\tau$ window. As a consequence, the wavenumber crossing operator returns no value (Section~\ref{sec:diagnostics}). The reverse $k_c$ trajectory begins at the largest $\tau$ for which $k_c$ is defined, near $k=1$, and rises toward $k_{\max}$ as $\tau$ decreases. The agreement of the empirical reverse $k_c$ with the theoretical calibrated trajectory over its domain is the central positive result. The trained DDPM recovers bands in the time-reversed order in which they were destroyed, as predicted in the symmetry argument of Section~\ref{sec:theory}.

\subsection{Connecting $k_c(\tau)$ to the spectral error}
\label{subsec:connect}

These results account for the location of the final-step error in column 7 of Fig.~\ref{fig:combined_power_2}. For a given $(\gamma, k_f)$, the reverse-step budget for a band near $k$ is $|d\tau/dk_c|$. Where $k_c(\tau)$ is steep with respect to $\tau$ the reconstruction budget is small; where it is shallow the budget is large. An aggressive $\gamma = 2$ schedule produces a steep $k_c(\tau)$ near the forcing scale and allocates few steps there. A gentle $\gamma = 8$ schedule produces a shallower $k_c(\tau)$ there and allocates more steps. At $k_f = 4$ the $\gamma = 2$ error is the largest of the four schedules (Section~\ref{subsec:recon}). Across the sweep the raw error is not monotonic in $\gamma$ (Fig.~\ref{fig:S_sweep}), and comparing the same wavenumber across different schedulers shows the effect of the reconstruction budget (Section~\ref{subsec:wiener}).

It is worth noting that this relationship does not by itself separate the scheduler step budget from the network's intrinsic frequency learning bias. Both result in larger reconstruction error at high $k$. Disentangling them fully would require varying the architecture at fixed scheduler, or constructing schedulers with equal high-$k$ budgets that differ elsewhere, which we do not attempt here. The scheduler-induced budget predicts the location of the error, a rise above $k_f$. The analytic $k_c(\tau)$ summarizes where in the spectrum the model has been given the most time to learn. Section~\ref{subsec:bandpdf} shows evidence that noise removal differs across wavenumber bands, and Section~\ref{subsec:wiener} tests how the error magnitude depends on the per-band budget allocated in the reconstruction process.

\subsection{Band-decomposed residual statistics}
\label{subsec:bandpdf}

\begin{figure}[H]
    \centering
    \includegraphics[width=\textwidth]{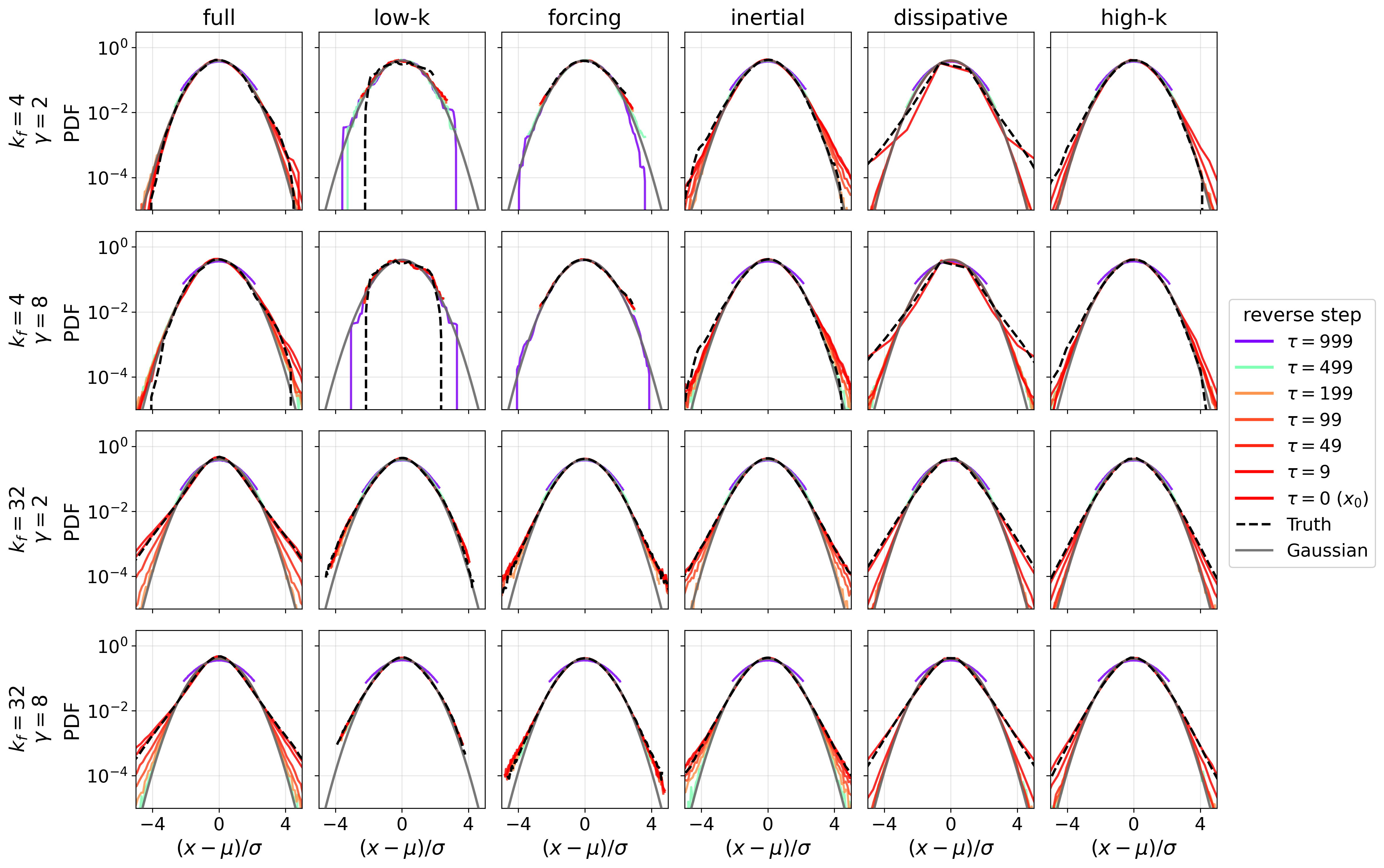}
    \caption{Band-decomposed vorticity PDFs along the reverse trajectory at the corners of the sweep, on a log density scale. Rows: $(k_f, \gamma) = (4, 2)$, $(4, 8)$, $(32, 2)$, $(32, 8)$. Columns: full field, then the low-$k$, forcing, inertial, dissipative, and high-$k$ bands (Section~\ref{sec:bands}). Colored curves are the states $x_\tau$ along the reverse trajectory at $\tau = 999, 499, 199, 99, 49, 9$, and $0$, with $x_0$ the fully denoised sample; color encodes the corresponding noise level (purple fully noised, red not noised). The black dashed curve is the ground truth and the dark gray curve the standard normal. Every curve is unitless, normalized to unit standard deviation, so curves at different noise levels overlay and only the shape differs. Statistics aggregate over seeds.}
    \label{fig:combined_pdfs_tau_power_2_linear}
\end{figure}

Figure~\ref{fig:combined_pdfs_tau_power_2_linear} tests whether noise is removed uniformly across the spectrum. For each corner configuration we filter the reconstruction at each reverse step into the regimes of Section~\ref{sec:bands}, plus a high-$k$ band, the union of the inertial and dissipative ranges, and plot the per-pixel vorticity PDF of each band alongside the full field. Every curve is normalized to unit standard deviation, isolating distribution shape as the key comparison.

The full-field PDF (column 1) tracks the ground truth for all four corners, consistent with the Gaussian predicted noise PDFs of Fig.~\ref{fig:combined_power_2}; the pointwise marginal statistics alone give no indication of a high-$k$ problem. The band decomposition shows scale-dependent structure that the full PDF averages out. At $k_f = 4$ the low-$k$ band is dominated by a few coherent vortices, its ground-truth PDF is compactly supported and non-Gaussian, and the reconstruction reproduces that support only near the final reverse steps. At the same forcing, the reconstructed dissipative and high-$k$ bands carry heavier tails than the ground truth at the final steps, an excess quantified in Section~\ref{subsec:kurtosis}. At $k_f = 32$ the reconstructed band PDFs track the ground truth across all bands and both schedulers.

\subsection{Scale-local intermittency}
\label{subsec:kurtosis}

\begin{figure}[H]
    \centering
    \includegraphics[width=\textwidth]{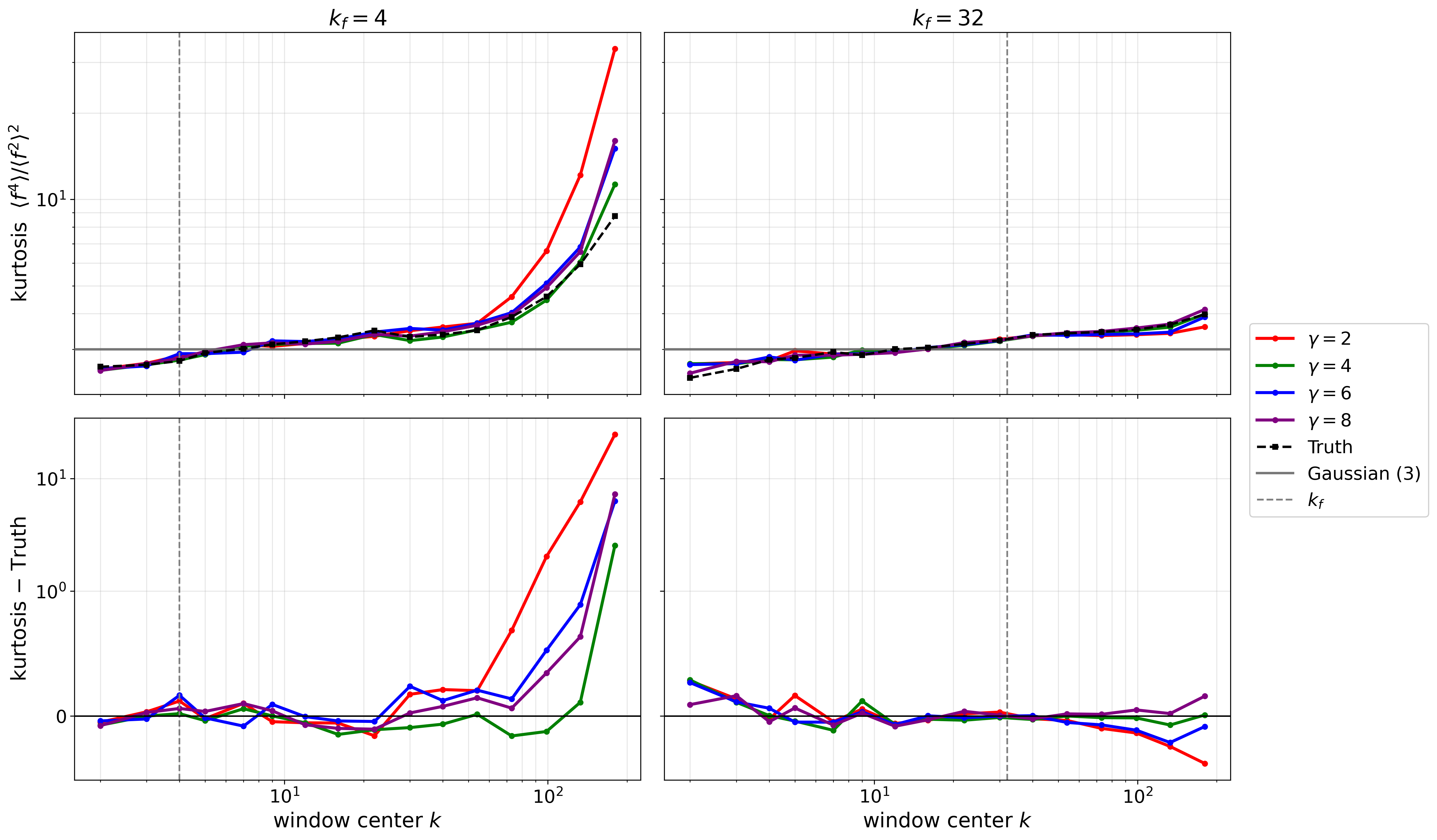}
    \caption{Scale-local kurtosis of band-passed vorticity at $k_f = 4$ (left) and $k_f = 32$ (right). Top row: kurtosis $\langle f^4 \rangle / \langle f^2 \rangle^2$ of vorticity filtered to half-octave windows, versus window center $k$, for each scheduler power and the ground truth; the solid gray line marks the Gaussian value of $3$ and the dashed vertical line marks $k_f$. The kurtosis is computed per seed and the median over seeds is shown, since a pooled fourth moment is dominated by a single outlying seed. Bottom row: difference from the ground truth on a symlog axis. At $k_f = 4$ every scheduler over predicts the kurtosis in the highest window, $\gamma = 2$ from $k \approx 99$ upward, and the overshoot is not monotonic in $\gamma$. At $k_f = 32$ all schedulers track the ground truth to within $0.4$.}
    \label{fig:kurtosis}
\end{figure}

The spectral error of Section~\ref{subsec:recon} measures second-order agreement. We check whether the reconstruction also reproduces higher-order, scale-local statistics, a question raised by the band-PDF tails of Section~\ref{subsec:bandpdf}. We quantify this tail behavior using the kurtosis $\langle f^4 \rangle / \langle f^2 \rangle^2$ of band-passed vorticity reconstructions. Each seed reconstruction is filtered to a half-octave window centered on wavenumber $k$, the kurtosis of the filtered field $f$ is computed for each of these seeds, and the median over seeds is reported, since a pooled fourth moment is dominated by a single outlying seed. Figure~\ref{fig:kurtosis} compares the four schedulers against the ground truth at $k_f = 4$ and $k_f = 32$.

At $k_f = 32$ the reconstructed kurtosis tracks the ground truth to within $0.4$ at all window centers and for all $\gamma$. At $k_f = 4$ the ground truth rises from near-Gaussian values at low $k$ to $8.7$ in the highest window ($k = 180$), the signature of small-scale intermittency. Under $\gamma = 2$ the kurtosis exceeds the ground truth by more than one unit in every window from $k \approx 99$ upward, and under the gentler schedulers only in the highest window. There $\gamma = 2$ reaches $33.5$, $\gamma = 6$ and $\gamma = 8$ reach $15.0$ and $16.0$, and $\gamma = 4$ stays nearest the ground truth at $11.3$. We see that the overshoot is not monotonic in increasing $\gamma$. The overshoot lies within the dissipative range $k \geq k_{\mathrm{cut}} = 80$, where the continuous budget is below one reverse step (Section~\ref{sec:bands}). These modes do not receive a dedicated reverse step, which is consistent with tails set within the final few steps. Also interesting is that the ordering differs from that of the spectral error. At $k_f = 4$ the median spectral error is lowest under $\gamma = 6$, while the kurtosis is closest to the ground truth under $\gamma = 4$. We conclude that second-order accuracy therefore does not imply fourth-order accuracy, and the scheduler that minimizes the spectral error is not the one that best reproduces small-scale intermittency at $k_f = 4$. 

\subsection{A quantitative test of the reconstruction budget mechanism}
\label{subsec:wiener}

\begin{figure}[H]
    \centering
    \includegraphics[width=\textwidth]{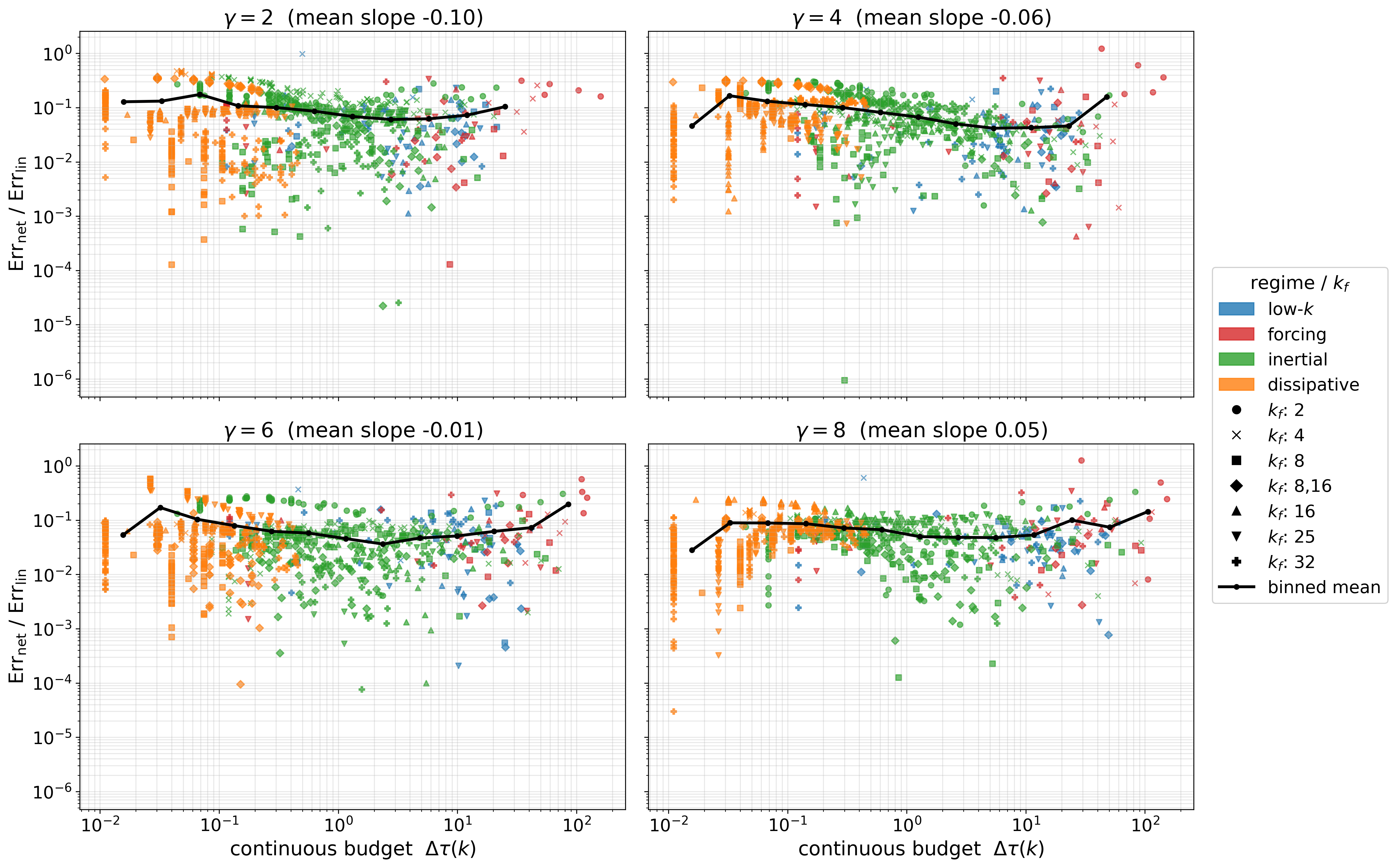}
    \caption{Wiener-normalized budget test, split by scheduler power with all forcings pooled. Each point is one wavenumber of one $(k_f, \gamma)$ configuration, showing the final network error normalized by the single-shot linear reference, $\mathrm{Err}_{\mathrm{net}}/\mathrm{Err}_{\mathrm{lin}}$ (Eqs.~\eqref{eq:norm_err} and~\eqref{eq:err_lin}), against the continuous budget $\Delta\tau(k)$ (Section~\ref{sec:bands}). Color encodes the wavenumber regime and marker the forcing. The black curve is the binned mean; its log-log slope is given in each panel title. Dissipative wavenumbers receive sub-step budgets, $\Delta\tau \approx 0.01$--$0.25$, and appear at the left of each panel. The ratio is below unity nearly everywhere. Its binned mean decreases weakly with $\Delta\tau$ for $\gamma = 2$ and $4$, and is close to flat for $\gamma = 6$ and $8$.}
    \label{fig:wiener_budget}
\end{figure}

\begin{figure}[H]
    \centering
    \includegraphics[width=\textwidth]{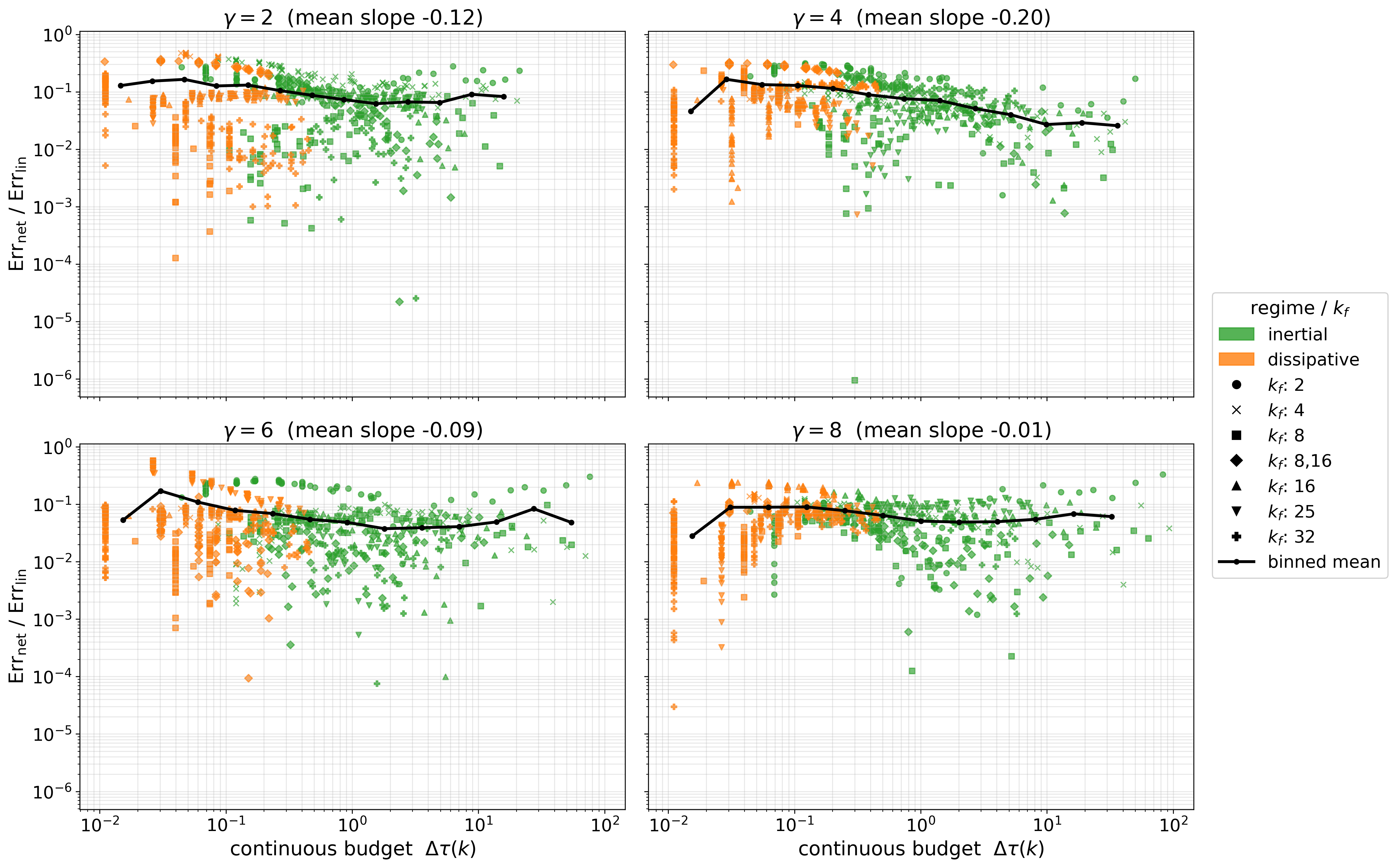}
    \caption{As Fig.~\ref{fig:wiener_budget}, restricted to the inertial and dissipative regimes, with the binned mean and its slope refit on this subset. These regimes carry the high-wavenumber deficit of Section~\ref{subsec:recon}. The refit slopes are negative for every scheduler on this subset, between $-0.20$ and $-0.01$.}
    \label{fig:wiener_budget_highk}
\end{figure}

The budget argument of Section~\ref{subsec:connect} predicts where in the spectrum the error concentrates in the reconstruction process. To test whether bands with fewer reverse steps result in higher error, we normalize the final network error by the error resulting from the linear reference of Section~\ref{sec:bands} and examine the ratio as a function of the continuous budget. The compared terms are both spectral errors of different reconstructions (Eqs.~\eqref{eq:norm_err} and~\eqref{eq:err_lin}), so their ratio $\mathrm{Err}_{\mathrm{net}}/\mathrm{Err}_{\mathrm{lin}}$ compares the power the iterative reverse process restores with the power a single linear estimate restores. Figure~\ref{fig:wiener_budget} shows this comparison ratio for every wavenumber and forcing, one panel per scheduler power. Figure~\ref{fig:wiener_budget_highk} restricts the comparison to the inertial and dissipative regimes, where the high-wavenumber deficit of Section~\ref{subsec:recon} is concentrated, to isolate the small-scale reconstruction behavior of the models.

The ratio lies below unity for nearly all wavenumbers, between $0.005$ and $0.30$ for the central $90\%$ of points, so the iterative reverse process restores spectral power that the single-pass Wiener estimate does not. The binned-mean log-log slopes over all regimes are $-0.10$, $-0.06$, $-0.01$, and $+0.05$ for $\gamma = 2, 4, 6, 8$, and $-0.12$, $-0.20$, $-0.09$, and $-0.01$ on the inertial and dissipative subset. Within a schedule, the all-regime trend is negative for $\gamma = 2$ and $4$, near zero for $\gamma = 6$, and slightly positive for $\gamma = 8$, while on the inertial and dissipative subset it is negative for every $\gamma$. The scatter at fixed $\Delta\tau$ spans about $1.2$ orders of magnitude (median width between the 10th and 90th percentiles), so the step count accounts for a minority of the variance across bands.

The pooled comparison mixes wavenumbers and forcings whose errors differ for reasons other than the budget. Comparing the same wavenumber across the four schedulers isolates the budget (Fig.~\ref{fig:S_paired}). For each $(k_f, k)$ we fit $\log \mathrm{Err}_{\mathrm{net}}$ on $\log \Delta\tau(k)$ across $\gamma$. Since $\bar{\alpha}_{\tau_f}$ is matched, $\mathrm{Err}_{\mathrm{lin}}$ is the same for every $\gamma$ at fixed $k$, and the slope is identical for the normalized ratio. In the inertial range the median slope is $-2.1$, and $74\%$ of the $196$ pairs $(k_f, k)$ for which a slope is defined have negative slopes, so at fixed wavenumber a schedule that assigns more steps to a band tends to reconstruct it with lower error. In the low-$k$ and forcing ranges the median slopes are $-0.16$ and approximately zero, with $59\%$ and $50\%$ of slopes negative. The dissipative range is excluded. For $527$ of its $529$ pairs with a defined budget, $\Delta\tau(k)$ varies by less than $10\%$ across $\gamma$, because the crossover traverses $k > 80$ during the earliest steps, where every schedule has $\beta_\tau \approx \beta_s$.

The step budget therefore predicts the location and ordering of the spectral deficit (Sections~\ref{subsec:budget} and~\ref{subsec:connect}), and at fixed wavenumber in the inertial range a larger budget lowers the error. Within a schedule the dependence is weak, since factors beyond the step count account for most of the variance across the wavenumber bands. Because $\bar{\alpha}_{\tau_f}$ is matched across schedulers (Section~\ref{sec:sweep}), the variance across $\gamma$ is not a terminal noise effect. A paired within-band budget test is also shown in Fig.~\ref{fig:S_paired}. The network's intrinsic frequency bias~\cite{rahaman2019spectral,wang2025analytical} remains a candidate for the variance across bands, and the tailored scheduler construction method presented in Section~\ref{subsec:design} provides a way to test it. 

\subsection{Spectrum-matched scheduler construction}
\label{subsec:design}

The unit-SNR condition of Eq.~\eqref{eq:SNR_unity} can be inverted to construct a scheduler from a target crossover trajectory, with no training required. Given a measured spectrum $S_0(k)$ and a target trajectory $k_c^{\mathrm{target}}(\tau)$, chosen for example to spend a prescribed number of steps in each band, the schedule that realizes it is
\begin{equation}
\label{eq:design_abar}
\bar{\alpha}_\tau = \frac{1}{1 + S_0\!\left(k_c^{\mathrm{target}}(\tau)\right)},
\qquad
\beta_\tau = 1 - \frac{\bar{\alpha}_\tau}{\bar{\alpha}_{\tau-1}}.
\end{equation}

\begin{figure}[H]
    \centering
    \includegraphics[width=\textwidth]{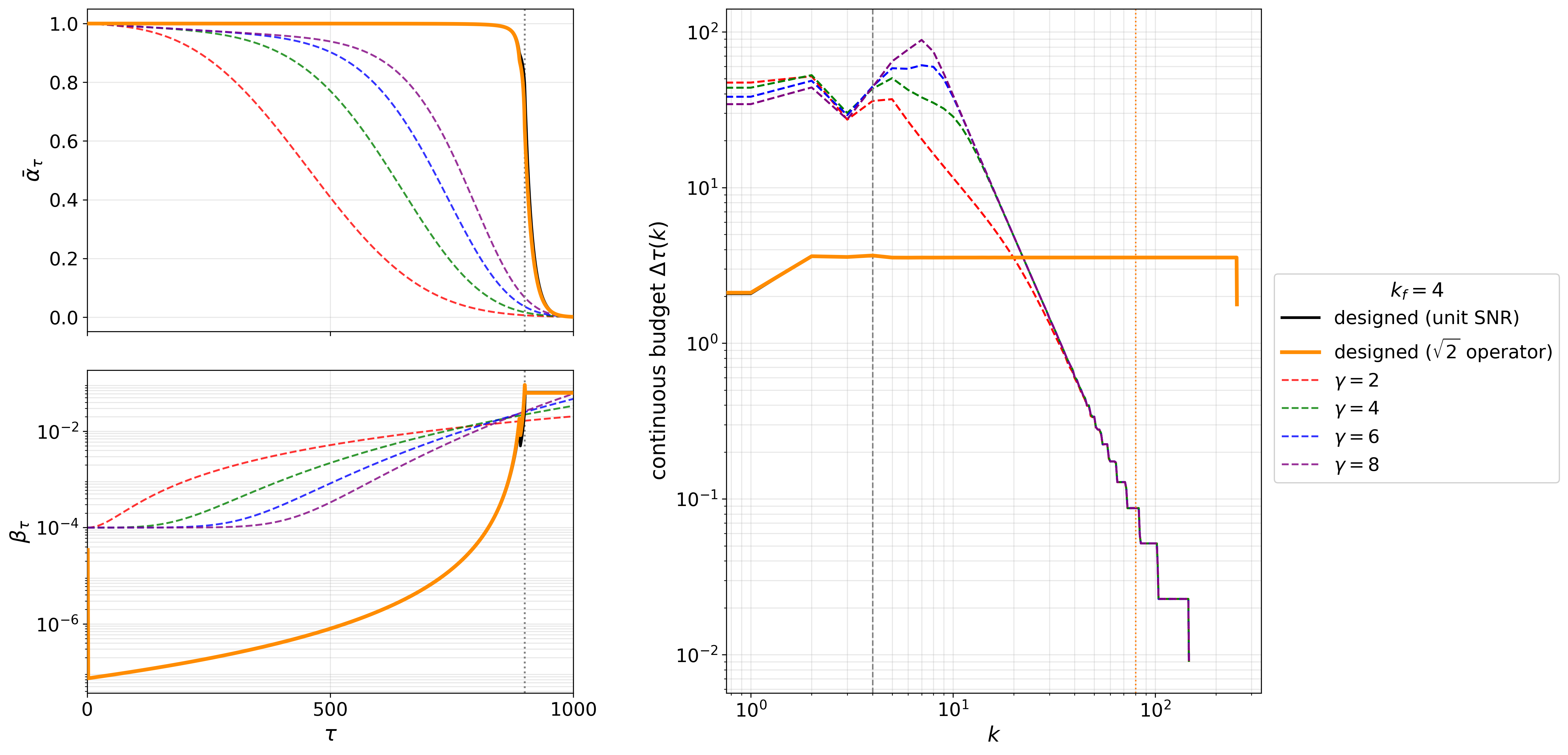}
    \caption{Spectrum-matched schedulers constructed from Eq.~\eqref{eq:design_abar} for the measured $k_f = 4$ spectrum and a target crossover linear in $\tau$, under the unit-SNR relation and the $\sqrt{2}$-operator relation of Section~\ref{subsec:design}. Shown are the cumulative schedule $\bar{\alpha}_\tau$ (top left), the increments $\beta_\tau$ (bottom left), and the resulting continuous budget $\Delta\tau(k)$ (right), with the four power-law schedules of Section~\ref{sec:sweep} (dashed) for reference. The crossover's domain ends at $\bar{\alpha} = 0.802$ (unit SNR) and $0.673$ ($\sqrt{2}$), beyond which a geometric continuation reaches $\bar{\alpha}_{\tau_f} \approx 10^{-3}$.}
    \label{fig:designed_scheduler}
\end{figure}

The first relation follows from solving $\bar{\alpha}\, S_0(k_c)/(1-\bar{\alpha}) = 1$ for $\bar{\alpha}$; the second from the definition $\bar{\alpha}_\tau = \prod_{i \leq \tau}(1 - \beta_i)$. The construction is well posed when $k_c^{\mathrm{target}}(\tau)$ decreases in $\tau$ and $S_0$ decreases in $k$, since then $\bar{\alpha}_\tau$ decreases and $\beta_\tau \in (0, 1)$. The initial boundary condition $\bar{\alpha}_0 \approx 1$ requires $S_0(k_c^{\mathrm{target}}(0)) \ll 1$, which holds when the target starts near $k_{\max}$, where the measured spectrum is far below the unit noise floor. At the other end the inversion terminates at $\bar{\alpha} = 1/(1 + S_0(1))$ when the target reaches the largest scale, which under the normalization of Section~\ref{sec:dataset} (spectral peak below the noise floor) is bounded away from zero. Driving $\bar{\alpha}_\tau \to 0$ therefore requires appending steps beyond the crossover's domain, the same late-$\tau$ window in which the empirical $k_c$ is undefined (Section~\ref{subsec:budget}); Eq.~\eqref{eq:design_abar} does not constrain $\beta_\tau$ there, and any monotone continuation to $\bar{\alpha}_{\tau_f} \approx 0$ may be used. A flat per-band budget, $\Delta\tau(k)$ constant, corresponds to a target linear in $\tau$; Eq.~\eqref{eq:design_abar} then concentrates the $\beta_\tau$ increments where the measured spectrum is steepest. Equation~\eqref{eq:design_abar} uses the unit-SNR condition. To match the calibrated budgets of Section~\ref{sec:bands}, which use the $\sqrt{2}$ operator of Eq.~\eqref{eq:kc_calibrated}, the first relation becomes $\bar{\alpha}_\tau = (1-2r_\tau)/(1-r_\tau)$ with $r_\tau = P_{\mathrm{data}}(k_c^{\mathrm{target}}(\tau))/P_{\mathrm{noise}}(k_c^{\mathrm{target}}(\tau))$, which requires $r_\tau < 1/2$. A related construction sets per-instance schedules for natural images from the power spectrum of each image, with the same relation between $\bar{\alpha}$ and the spectrum scaled by a tolerance factor~\cite{esteves2026spectrally}. The construction here differs in that its target is a crossover trajectory, and hence a per-band step budget, for a physical spectrum shared across the dataset. Figure~\ref{fig:designed_scheduler} shows both constructions for the measured $k_f = 4$ spectrum and a target linear in $\tau$ from $k = 254$ to the spectral peak over $\tau = 1$--$900$, with the measured spectrum made non-increasing above its peak and a geometric continuation to $\bar{\alpha}_{\tau_f} \approx 10^{-3}$. The crossover's domain ends at $\bar{\alpha} = 0.802$ under the unit-SNR relation and $0.673$ under the $\sqrt{2}$ relation, and across forcings at $0.747$--$0.961$ and $0.488$--$0.957$, respectively. The remainder of the schedule is the unconstrained continuation. These endpoints use the transverse-averaged spectrum of Section~\ref{sec:diagnostics}. With the larger per-mode spectrum, the crossover's domain would extend to smaller $\bar{\alpha}$. The budget of the $\sqrt{2}$ design is approximately flat. We present it as a proposed construction rather than as a validated design rule. Training a model under a spectrum-matched schedule and testing whether the high-$k$ deficit decreases is the direct follow-up experiment.

\section{Conclusion}

We have given a quantitative account of why diffusion models struggle to reconstruct high-wavenumber features of 2-D turbulence, organized around the $k$-crossover wavenumber $k_c(\tau)$ defined by $\mathrm{SNR}(k_c,\tau)=1$. The noised power spectrum decomposes into a wavenumber-dependent signal term and a flat noise term (Eq.~\eqref{eq:spectrum_decomposition}). The resulting $k_c(\tau)$ is set jointly by the data spectrum and the cumulative scheduler. The per-step ELBO loss in the Fourier domain drives the model to learn spectral bands in the order $k_c(\tau)$ traverses them, low to high $k$. An aggressive scheduler sweeps the range near the forcing scale in few steps and reduces the reconstruction budget for those modes.

These predictions are tested across the $28$ model sweep. The empirical forward $k_c(\tau)$ matches the calibrated prediction to within a few wavenumbers; the empirical reverse $k_c(\tau)$ recovers bands in the predicted time-reversed order; and the final-step spectral error rises above $k_f$. Band-decomposed residual statistics confirm that the deficit is concentrated in specific wavenumber bands and is masked by aggregate, pointwise diagnostics. The Wiener-normalized comparison shows that, at fixed wavenumber in the inertial range, a band given more reverse steps has lower error in most cases (median log-log slope $-2.1$ across schedulers), while within a single schedule the dependence on the step count is weak. The scale-local kurtosis shows that spectral accuracy does not extend to fourth-order statistics, whose small-scale error is not monotonic in $\gamma$ and is actually smallest at $\gamma = 4$ in our experiments.

There are several limitations that restrict the span of our conclusions. The analysis does not separate the scheduler-induced reconstruction budget effect from the network's intrinsic frequency bias. Separating these effects would require architecture or scheduler experiments designed to decouple the two. The construction of Section~\ref{subsec:design} proposes a scheduler ablation, through targets with equal high-$k$ budgets that differ elsewhere, and a forward process with equal SNR across wavenumbers~\cite{falck2025fourier} removes the allocated budget variances altogether. Furthermore, it also does not separate the training-time budget, the frequency with which gradients visit a band under uniform $\tau$ sampling in training, from the sampling-time budget, the number of reverse updates a band receives. Non-uniform weighted sampling of $\tau$ during training, or re-spacing the reverse steps at fixed training weights, would move one budget while holding the other fixed. 

The theoretical predictions assume a piecewise power-law spectrum and Gaussian noise statistics. Extension of this analysis to anisotropic spectra, 3-D turbulence, or non-Gaussian corruption processes is left to future work. Worth reiterating for clarity, we study unconditioned generation from noise, while applications of generative models in SciML often use conditioned state generation. How $k_c(\tau)$ governs error in conditional settings such as super-resolution and temporal rollout, where spectral consistency matters most for SciML, is a natural next step.

The broader implication is that scheduler design for SciML diffusion models is not a routine hyperparameter choice but a direct lever on which spectral bands the model has the budget to learn. The $k_c(\tau)$ framework turns this lever into a design tool. Given a target spectrum and a per-wavenumber error tolerance, the construction of Section~\ref{subsec:design} (Eq.~\eqref{eq:design_abar}) produces the schedule whose reverse-step budget matches the spectral steepness, rather than inheriting one from image-generation defaults. Training under a spectrum-matched schedule and testing whether the high-$k$ deficit closes is the direct validation, which we leave to future work.

\section*{Data availability statement}

The scripts required to regenerate the results presented in this study are openly available on Zenodo at \url{https://doi.org/10.5281/zenodo.25036594}.

\section*{Author contributions}

L.L.-J. and A.C. designed the experiments. L.L.-J. led the code development. L.L.-J. and T.S.-P. carried out the variation tests across forcing wavenumbers and scheduler exponents. L.L.-J., A.S., and A.C. developed the theoretical models of the observed behavior. All training and sampling runs were performed on NVIDIA A100 GPUs.

\section*{Conflict of interest}

The authors declare no conflict of interest.

\section*{Acknowledgements}
The authors acknowledge the support from the
National Science Foundation (grant no. 2425667), DARPA APaQus program, the Sloan Foundation,
and Schmidt Sciences, LLC.

During the preparation of this manuscript, the authors used Claude (Anthropic, Claude Fable 5.2) to support cleanup and refactoring of the analysis and plotting code, language editing of the draft, and checks of the mathematical derivations and of the internal consistency of the text. The authors reviewed and verified all AI-assisted output and assume responsibility for the accuracy and integrity of the manuscript.

\printbibliography


\clearpage
\appendix

\section*{Supplementary information}
\setcounter{figure}{0}
\renewcommand{\thefigure}{S\arabic{figure}}

This supplement collects four figures that support statements in the main text. Figure~\ref{fig:S_spectra} documents the spectral fits of Section~\ref{sec:theory}, Fig.~\ref{fig:S_paired} the paired budget test of Section~\ref{subsec:wiener}, Fig.~\ref{fig:S_sweep} the full-sweep error behind Section~\ref{subsec:recon}, and Fig.~\ref{fig:S_stationarity} the stationarity of the simulations described in Section~\ref{sec:dataset}.

\subsection*{Vorticity spectra and fitted exponents}

\begin{figure}[H]
    \centering
    \includegraphics[width=\textwidth]{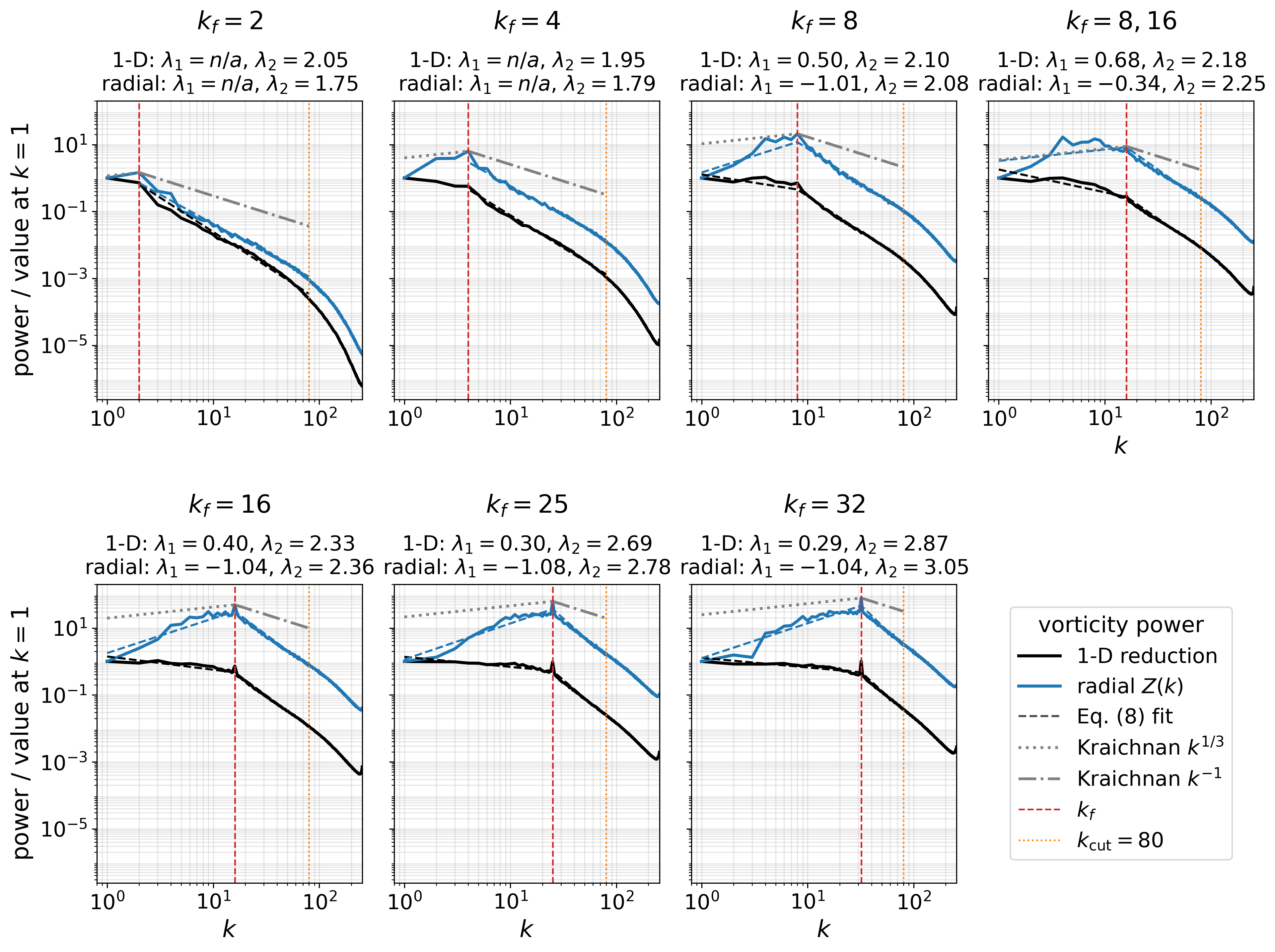}
    \caption{Vorticity power spectra for every forcing, in the 1-D reduction of Section~\ref{sec:diagnostics} used throughout (black) and as the radial (shell-integrated) enstrophy spectrum $Z(k)$ (blue), with the fits of Eq.~\eqref{eq:power_inertial_2d} (dashed), the Kraichnan enstrophy-spectrum slopes $k^{1/3}$ and $k^{-1}$ (gray) for reference, $k_f$ (red dashed), and $k_{\mathrm{cut}} = 80$ (orange dotted). Each spectrum is normalized to its value at $k = 1$, and the panel titles give the fitted exponents. The fitted high-$k$ slopes of the two spectra agree to within $0.1$ for $k_f = 8$--$25$ and within $0.3$ for every forcing. The low-$k$ branch decays slightly in the 1-D reduction ($\lambda_1 = 0.29$--$0.68$ for $k_f \geq 8$) and rises in the radial spectrum ($\lambda_1 \approx -1.0$ for the single-wavenumber forcings $k_f \geq 8$ and $-0.34$ for $k_f = [8,16]$).}
    \label{fig:S_spectra}
\end{figure}

Figure~\ref{fig:S_spectra} compares two reductions of the vorticity power spectrum for every forcing. The 1-D reduction of Section~\ref{sec:diagnostics} is the quantity used throughout the analysis, and the radial spectrum $Z(k)$ is the shell-integrated enstrophy spectrum. Each spectrum is normalized to its value at $k = 1$, and the panel titles give the exponents of Eq.~\eqref{eq:power_inertial_2d} fitted to each. The figure supports two statements of the main text. First, the 1-D reduction preserves the high-$k$ slope of the shell-integrated spectrum, as Eq.~\eqref{eq:oned_powerlaw} predicts. The fitted $\lambda_2$ of the two spectra differ by at most $0.09$ for $k_f = 8$--$25$, and by $0.16$--$0.30$ at $k_f = 2$, $4$, and $32$. Second, the low-$k$ branches differ in sign. The radial spectrum rises below $k_f$, approximately as $k^{1.0}$ for the single-wavenumber forcings $k_f \geq 8$ and as $k^{0.34}$ for $k_f = [8,16]$, while the 1-D reduction decays slightly, with $\lambda_1 = 0.29$--$0.68$. A rising branch has a transverse integral dominated by the break at $k_f$ (Section~\ref{sec:diagnostics}), which accounts for this difference. For $k_f = 2$ and $4$, fewer than three wavenumbers lie below $k_f - \delta$, and $\lambda_1$ is not fitted. Above $k_f$ both spectra are steeper than the Kraichnan reference $k^{-1}$, as discussed in Section~\ref{sec:theory}.

\subsection*{Paired within-band budget test}

\begin{figure}[H]
    \centering
    \includegraphics[width=\textwidth]{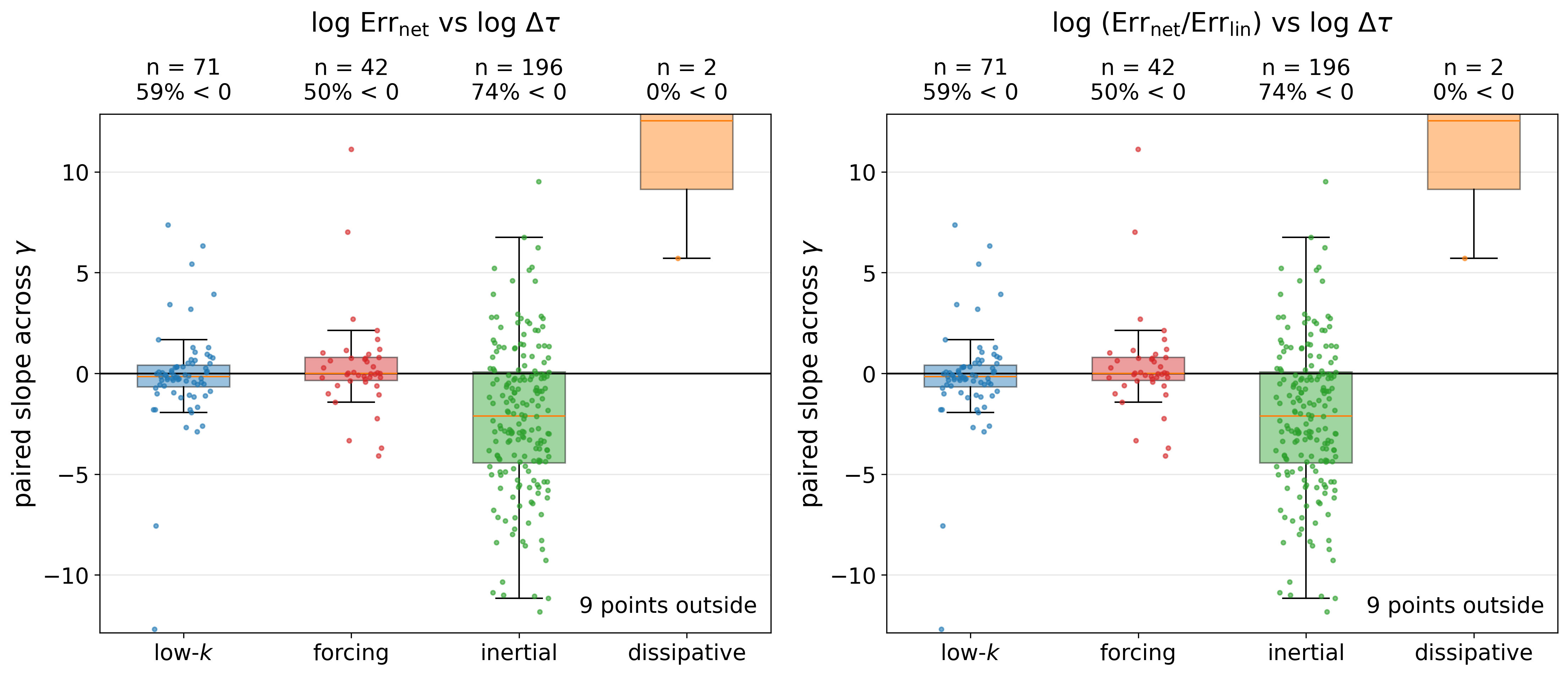}
    \caption{Paired within-band budget test. For each forcing and wavenumber, the slope of $\log \mathrm{Err}_{\mathrm{net}}$ (left) and of $\log(\mathrm{Err}_{\mathrm{net}}/\mathrm{Err}_{\mathrm{lin}})$ (right) against $\log \Delta\tau(k)$ across the four schedulers, grouped by regime. The two panels coincide because $\mathrm{Err}_{\mathrm{lin}}$ does not depend on $\gamma$. Boxes mark the interquartile range and median, and the labels above each box give the number of $(k_f, k)$ pairs and the fraction of negative slopes. Negative slopes indicate lower error where a schedule assigns more steps. Only $2$ dissipative pairs have budgets that vary by more than $10\%$ across $\gamma$ (Section~\ref{subsec:wiener}). Nine points fall outside the plotted range.}
    \label{fig:S_paired}
\end{figure}

Figure~\ref{fig:S_paired} shows the paired test of Section~\ref{subsec:wiener}. For each forcing and wavenumber, the final-step error of the four models that share that forcing is regressed on the continuous budget $\Delta\tau(k)$ across $\gamma$ in log-log coordinates, and the slope is plotted by regime. A negative slope means that the schedules assigning more steps to that wavenumber reconstruct it with lower error. The left panel uses the raw error $\mathrm{Err}_{\mathrm{net}}$ and the right panel the ratio $\mathrm{Err}_{\mathrm{net}}/\mathrm{Err}_{\mathrm{lin}}$. The two panels coincide because $\bar{\alpha}_{\tau_f}$ is matched across schedulers, so $\mathrm{Err}_{\mathrm{lin}}$ is the same for every $\gamma$ at fixed $k$ (Section~\ref{sec:bands}). In the inertial range, $74\%$ of the $196$ slopes are negative, with median $-2.1$. In the low-$k$ range ($71$ pairs) and the forcing band ($42$ pairs) the slopes scatter about zero, with $59\%$ and $50\%$ negative. Only $2$ dissipative pairs remain, because for the other $527$ the budget varies by less than $10\%$ across $\gamma$, too little to define a slope. These two are shown for completeness and are not interpreted.

\subsection*{Final-step error across the full sweep}

\begin{figure}[H]
    \centering
    \includegraphics[width=\textwidth]{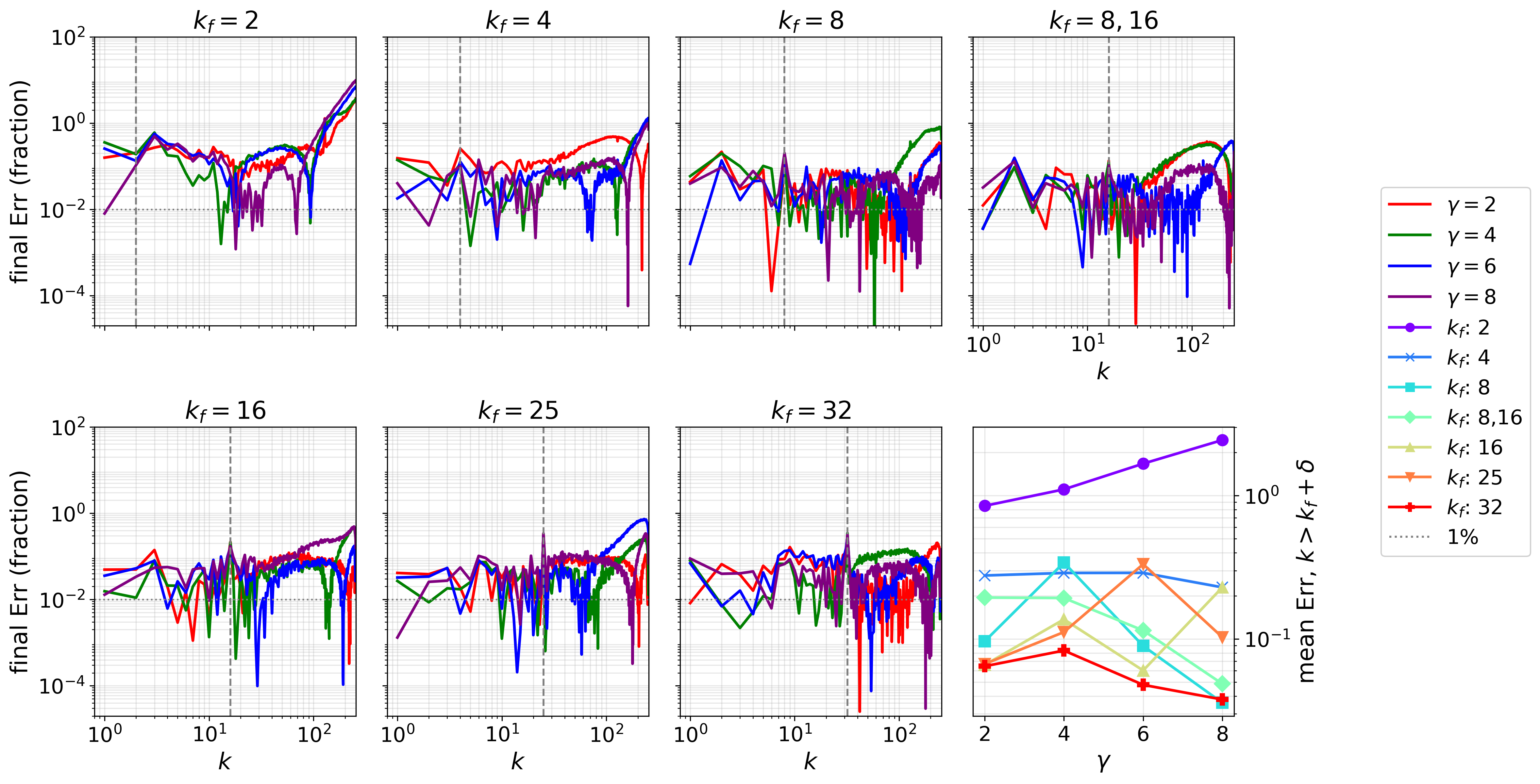}
    \caption{Final-step normalized spectral error (Eq.~\eqref{eq:norm_err}) of all $28$ models, one panel per forcing with one curve per scheduler, with $k_f$ marked (gray dashed) and $1\%$ error marked (dotted). The last panel shows the mean error over $k > k_f + \delta$ for each forcing as a function of $\gamma$.}
    \label{fig:S_sweep}
\end{figure}

Figure~\ref{fig:S_sweep} shows the final-step normalized spectral error of every model in the sweep, one panel per forcing with one curve per scheduler, together with a summary panel of the mean error over $k > k_f + \delta$ as a function of $\gamma$. It supports the full-sweep statements of Section~\ref{subsec:recon}, which the corner configurations of Fig.~\ref{fig:combined_power_2} cannot show alone. The mean high-$k$ error decreases monotonically with $\gamma$ for only one of the seven forcings. At $k_f = 2$ it is the largest of the sweep, exceeds unity, and increases with $\gamma$. At the other forcings it lies between about $0.04$ and $0.3$. The raw error is therefore not a monotonic function of the scheduler, which motivates the paired comparison of Fig.~\ref{fig:S_paired}.

\subsection*{Stationarity of the simulations}

\begin{figure}[H]
    \centering
    \includegraphics[width=\textwidth]{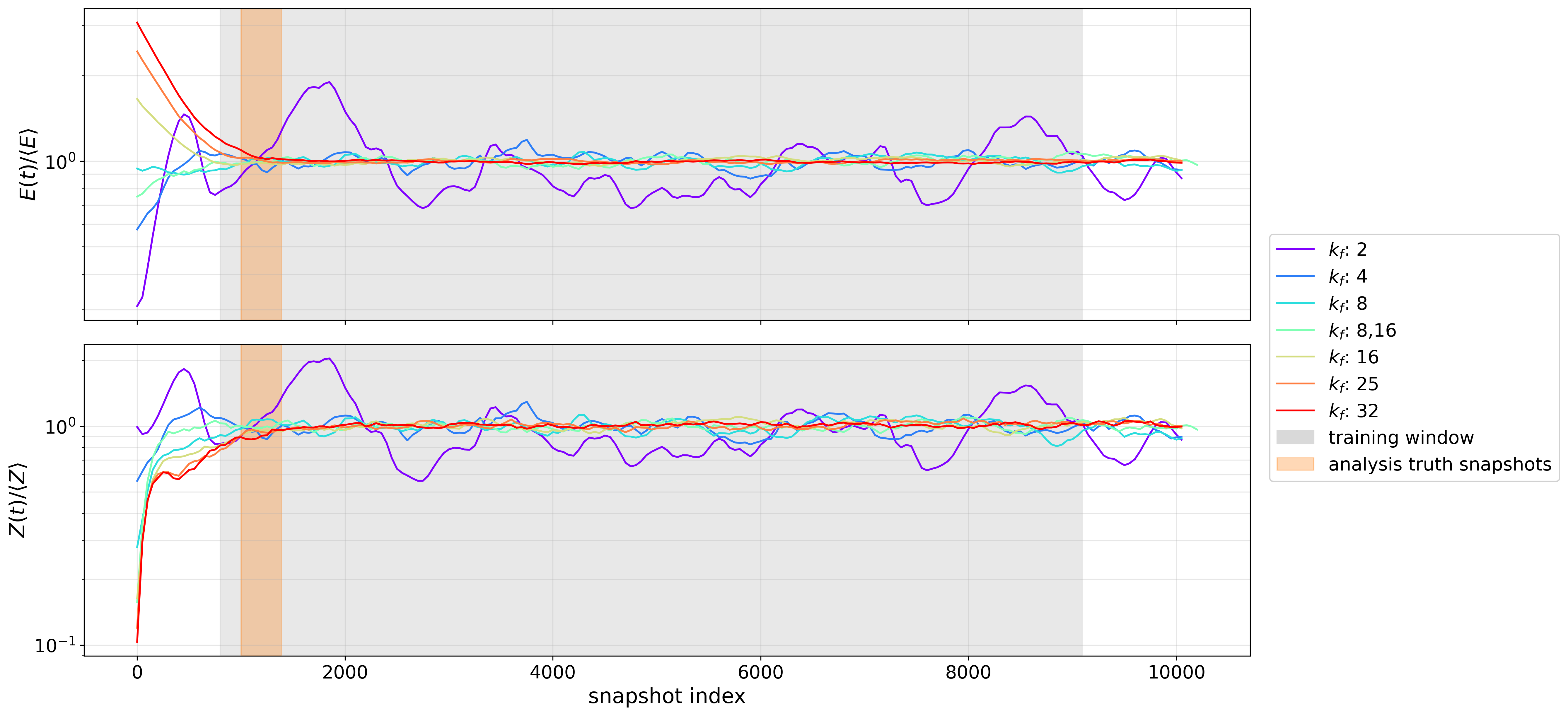}
    \caption{Domain-averaged energy (top) and enstrophy (bottom) of the seven simulations, normalized by their time means, as functions of snapshot index. Training is done during steps post spin up for the simulation initial conditions across the forcings. The training window (gray) and the ground-truth snapshots used in the analysis (orange) are shaded (Sections~\ref{sec:dataset} and~\ref{sec:training}).}
    \label{fig:S_stationarity}
\end{figure}

Figure~\ref{fig:S_stationarity} shows the domain-averaged energy and enstrophy of each simulation, normalized by their time means, as functions of snapshot index. The gray band marks the training window (snapshots $800$--$9{,}096$, Section~\ref{sec:training}) and the orange band the ground-truth snapshots used in the analysis (indices $1{,}000$--$1{,}390$). The spin-up transient is largely complete by the start of the training window. Over the training window the energy and enstrophy of every forcing except $k_f = 2$ stay close to their means. At $k_f = 2$ they vary between roughly $0.6$ and $2$ times their means, with relative standard deviations of $0.27$ for energy and $0.32$ for enstrophy (Section~\ref{sec:dataset}). The ground-truth snapshots lie inside the training window, so the spectral errors of Section~\ref{subsec:recon} measure fidelity to the training distribution (Section~\ref{sec:diagnostics}).

\end{document}